\documentclass[11pt]{article}

\usepackage[journal=jcap,stage=submission,logging=stdout]{jsty3-author}
\publicationLanguage{eng}

\usepackage[utf8]{inputenc}
\usepackage{lscape} 
\usepackage{makecell}
\usepackage{amssymb}
\usepackage{xparse}
\usepackage{amsmath}
\usepackage{graphicx} 
\usepackage{subcaption} 
\usepackage{color} 
\usepackage{verbatim} 
\usepackage{longtable} 
\usepackage{epsf} 
\usepackage{bm}
\usepackage{textcomp}
\usepackage{gensymb}
\usepackage{geometry}

\usepackage{maybemath}
\usepackage{upgreek}
\usepackage[italic]{hepparticles}
\usepackage{subdepth}
\usepackage{physics}
\usepackage{url}
\usepackage{multirow}
\usepackage{multicol}

\usepackage{aas_macros}

\usepackage[colorlinks=true]{hyperref}
\hypersetup{citecolor = blue, linkcolor = blue, urlcolor = blue}

\usepackage{lineno}
\AddToHook{begindocument}{\nolinenumbers}
\DraftwatermarkOptions{stamp=false}

\title{Constraining the Inner Galactic Dark Matter Density Profile with the Cherenkov Telescope Array Observatory}

\author{a,b}{Jaume Zuriaga-Puig}{jaume.zuriaga@csic.es}{0000-0003-0652-6700}
\author{c}{Viviana Gammaldi}{viviana.gammaldi@ceu.es}{0000-0003-1826-6117}
\author{d,e}{Judit Pérez-Romero}{judit.perez@ific.uv.es}{0000-0002-9408-3120}
\author{d,f,g}{Christopher Eckner}{ceckner@iac.es}{0000-0002-5135-2909}
\author{d}{Gabrijela Zaharijaš}{gabrijela.zaharijas@ung.si}{0000-0001-8484-7791}

\affiliation{a}{Instituto de Física Teórica, IFT UAM-CSIC, Calle Nicolás Cabrera 13-15, Campus de Cantoblanco, E-28049 Madrid, Spain}
\affiliation{b}{Departamento de Física Teórica, Mod. 15, Universidad Autónoma de Madrid, E-28049 Madrid, Spain}
\affiliation{c}{Department of Information Technology, Escuela Politécnica Superior, Universidad San Pablo-CEU, CEU Universities, Campus Montepríncipe, Boadilla del Monte, Madrid 28668, Spain}
\affiliation{d}{Center for Astrophysics and Cosmology, University of Nova Gorica, Vipavska 11c, 5270, Ajdovščina, Slovenia}
\affiliation{e}{Instituto de Física Corpuscular, IFIC Universitat de València-CSIC, Parc Científic, E-46980 Paterna, Valencia, Spain}
\affiliation{f}{Instituto de Astrofísica de Canarias, E-38205 La Laguna, Tenerife, Spain}
\affiliation{g}{Universidad de La Laguna,
Dpto.~Astrofísica, E-38206 La Laguna, Tenerife, Spain}

\abstract{The Galactic Center (GC) is one of the preferred targets in the search for gamma-ray signals of thermal dark matter (DM) due to its proximity and high DM content. GC observations yield the strongest constraints for well-known DM models, such as Weakly Interacting Massive Particles (WIMPs) and a possible fit for a multi-TeV WIMP candidate. In this context, the forthcoming Cherenkov Telescope Array Observatory (CTAO) will improve the sensitivity to DM signals in the TeV regime, thanks to both its expected angular resolution and flux sensitivity. In this work, we focus on a wide range of cuspy and spiked DM density profile distributions, including state-of-the-art modeling of the GC astrophysical emission, to estimate the expected sensitivity of the CTAO to a DM annihilation signal within the inner $3.5^\circ$ of the GC. Based on the previous GC CTA Consortium paper~\cite{Acharyya_2021}, we first update the detection prospects and projected upper limits on the annihilation cross-section, showing that the projected constraints are expected to rule out the thermal relic cross-section from $\sim 100$ GeV to $\sim 40$ TeV for NFW or Einasto profiles. Secondly, we present a novel approach to recover information on the DM density profile without assuming any specific morphology or spatial templates. This approach allows us to recover valuable information on the morphology of the DM density distribution in the inner $\sim 500$ pc of the GC, where the dynamical constraints alone cannot give robust constraints. We find that, in the conservative case of no DM signal, the gNFW profiles can be constrained for $\gamma \gtrsim 1$ for DM masses of the order of 1 TeV. On the other hand, the gamma-ray cutoff detected in the very inner region appears to be consistent with the hypothesis of a DM spike made of a 35 TeV WIMP candidate.}

\begin{document}

\section{Introduction}

One of the biggest unanswered mysteries in physics is the nature of dark matter (DM). A wide range of observations, from local measurements such as Galactic rotation curves \cite{2019ApJ...870L..10M, 2019JCAP...03..033B, 2021PDU....3200826B, 2017MNRAS.465...76M}, to cosmological scale studies like the cosmic microwave background \cite{2020A&A...641A...6P} or the Big Bang nucleosynthesis \cite{2009NJPh...11j5028J}, point out that $\sim 84 \%$ of the total matter content of the Universe is in the form of non-baryonic cold DM (for a review, see e.g., \cite{2018RvMP...90d5002B, 2024arXiv240601705C}). Assuming that DM is a particle, one of the most widely studied candidates in the community is the Weakly Interacting Massive Particle (WIMP) \cite{Bertone:2004pz, 2018RvMP...90d5002B, 2024arXiv240601705C}. Thermally produced, WIMPs can naturally explain the present DM abundance $\Omega_\mathrm{CDM}h^2 \simeq 0.12$~\cite{2020A&A...641A...6P} considering a thermal freeze-out mechanism. In this scenario, the thermally averaged annihilation cross-section needed is of the order of the electroweak scale $\langle \sigma v \rangle_\mathrm{th} \simeq 3 \times 10^{-26}  \,  \mathrm{cm^3}  \,  \mathrm{s^{-1}}$, also known as the thermal relic annihilation cross-section. As a product of this annihilation, Standard Model (SM) particles are created, making WIMPs detectable with our instruments.

There are three main strategies for detecting WIMPs. One possible way is to detect the potential interactions between the DM and SM particles in direct detection experiments~\cite{2019JPhG...46j3003S}; another is to produce the DM particles directly in colliders \cite{2018ARNPS..68..429B}, and, the focus of this work, via indirect searches. Indirect DM searches, rather than detecting the DM particle itself, aim to identify the final products of its annihilation or decay, whose main messengers are neutrinos, cosmic rays (CR), or, in our case, gamma rays.

Among the possible targets for gamma-ray indirect DM searches, nearby systems with large expected DM content are particularly promising. Some of the most well-studied targets for gamma-ray indirect DM searches in the literature are dwarf galaxies, such as dwarf spheroidal galaxies (dSphs) and the more recently proposed dwarf irregular galaxies (dIrrs), galaxy clusters, and the Galactic Center (GC). Dwarf galaxies have the advantage that, apart from being DM-dominated, they are nearby galaxies orbiting the Milky Way (MW) whose astrophysical gamma-ray background is expected to be low, usually providing solid and competitive constraints \cite{McDaniel:2023bju, 2022PDU....3500912A, 2020PhRvD.102f2001A, 2025MNRAS.tmp.1704A, 2022arXiv220914370H, Gammaldi:2017mio, 2021PhRvD.104h3026G, 2026arXiv260504890Z}. On the other hand, galaxy clusters are the most massive gravitationally bound objects in the Universe, and despite their distances, their expected annihilation/decay signals can be significant \cite{2023PhRvD.107h3030D, 2024JCAP...10..004A}. Finally, the GC is the nearest DM-rich object, whose associated DM flux is expected to be the brightest in the sky, making the GC a compelling target for indirect DM studies providing the best constraints, especially for annihilating WIMPs \cite{Di_Mauro_2021, Acharyya_2021, 2012PhRvD..86j3506C, PhysRevLett.129.111101, 2025arXiv251103350M, 2023JCAP...11..063Z, 2013JCAP...04..051C}. Apart from these astrophysical targets, there is an extended list in the literature of other objects, such as dark subhalos~\cite{2020PhRvD.102j3010D, Coronado-Blazquez:2021avx} or stellar streams \cite{2025JCAP...09..003F}.

The GC is one of the most interesting targets among astrophysical sources due to the complexity of its observed emission~\cite{2015APh....71...45V, 2018A&A...612A...9H}. There are two main identified components to the emission: 1) the localized resolved sources populating the region; and 2) a diffuse background emission, created by CRs that emit gamma rays after interacting with molecular clouds and by the addition of fainter and unresolved sources. As a result, the GC has been extensively observed by several gamma-ray observatories (\textit{Fermi}-LAT~\cite{2016ApJ...819...44A}, H.E.S.S.~\cite{2006ApJ...636..777A, PhysRevLett.129.111101, 2018A&A...612A...1H, 2018A&A...612A...9H}, MAGIC~\cite{2020A&A...642A.190M}, VERITAS~\cite{2021ApJ...913..115A}, HAWC~\cite{2024ApJ...973L..34A} and the CTAO LST-1~\cite{Abe:2025qbu}). The diffuse emission in the GC is characterized by a power law with no indication of a cutoff in the TeV range, and also by a notably bright emission in the inner 200 pc attributed to a group of dense molecular clouds. This region, named the Galactic Ridge (observed by H.E.S.S.~\cite{2018A&A...612A...9H}, MAGIC~\cite{2020A&A...642A.190M}, VERITAS~\cite{2016ApJ...821..129A}, and HAWC~\cite{2024ApJ...973L..34A}), is generally defined, in galactic coordinates, as $|l| < 1^\circ$ and $|b| < 0.3^\circ$.

Among the different localized sources in the GC region, HESS~J1745-290 deserves special interest~\cite{2016Natur.531..476H, 2020A&A...642A.190M, 2024ApJ...973L..34A}. This source is spatially compatible with the position of Sgr~A*, being located in the dynamical center of the Galaxy and the peak of the Galactic DM density profile. Regarding the gamma-ray emission of this source, the origin of this emission remains debated—e.g., magnetic reconnection processes~\cite{2016Natur.531..476H, 2019ApJ...879....6R} or the magnetic Penrose process~\cite{2026arXiv260904051C} created by the supermassive black hole (SMBH) Sgr~A*, a bright pulsar candidate~\cite{2006MNRAS.367..937W} or DM annihilation from a very steep DM density profile, in the form of a DM spike \cite{2013JCAP...04..051C, 2023JCAP...11..063Z, 2012PhRvD..86j3506C, 2016PhRvD..94l1301G}, among others. The H.E.S.S. and MAGIC collaborations found that its surrounding emission is consistent with a CR population with a density that approximately follows $\rho_\mathrm{CR} \propto r^{-1}$, or even with a steeper profile, extending up to $\sim 200$ pc \cite{2016Natur.531..476H, 2020A&A...642A.190M}. However, its estimation is subject to many uncertainties, since it relies on the reconstruction of the positions of the molecular clouds in the Galactic Ridge inferred from simulations and observations.

Focusing on the search for signals from annihilating WIMPs in the GC, several issues must first be addressed. Given its rich source population and bright diffuse component, the total astrophysical emission can be very challenging to model and disentangle from the potential DM signal. On the other hand, the uncertainties in the inner region of the DM profile can significantly alter the results. In the case of the MW, although it can be constrained at kpc scales both by observations and numerical simulations, at smaller scales there is a lack of strong constraints from both simulations \cite{2017MNRAS.467..179G, 2018MNRAS.480..800H, 2016MNRAS.457.1931S, 2014MNRAS.437..415D} and dynamical observations \cite{2015A&A...578A..14C, 2017MNRAS.465...76M, 2019JCAP...03..033B}, which translates to uncertainties in modeling the annihilation flux. Several gamma-ray telescopes have already investigated the GC for indirect DM searches. The most well-known case is in the MeV-GeV DM mass range, where it has been widely discussed whether the GC excess detected by \textit{Fermi}-LAT originates from annihilating DM or from an undetected population of millisecond pulsars \cite{Di_Mauro_2021, 2025arXiv251103350M, 2022arXiv220914370H}. At heavier masses, in the GeV-TeV DM mass range, the HAWC \cite{2025arXiv250906210A}, H.E.S.S. \cite{PhysRevLett.129.111101}, MAGIC \cite{2023PhRvL.130f1002A} and VERITAS \cite{2023arXiv230912403R} collaborations have published very competitive constraints in this same mass range. Another possibility proposed in the literature is a multi-TeV WIMP candidate that is consistent with the observed emissions in the GC at these high energies with gamma rays, neutrinos and antiprotons~\cite{2012PhRvD..86j3506C, 2013JCAP...04..051C, 2014PhRvD..90d3004C, 2015JCAP...03..041C, 2016PhRvD..94l1301G, 2023JCAP...11..063Z}.

The sensitivity to such a potential DM signal will substantially be improved by the upcoming Cherenkov Telescope Array Observatory (CTAO) \cite{2019scta.book.....C}, the future gamma-ray ground-based observatory that will have a flux sensitivity 1 order of magnitude better than the current generation of Imaging Air Cherenkov Telescopes (IACTs), with an unprecedented angular resolution, reaching $\sim 0.02^\circ$ at 100 TeV and $68 \%$ confidence level (CL) for the Alpha Configuration\footnote{For more information on the Alpha Configuration expected performance, see \href{https://www.ctao.org/for-scientists/performance/}{https://www.ctao.org/for-scientists/performance/}}. With two operating sites, located in the northern (La Palma, Spain) and southern hemispheres (Atacama Desert, Chile, a privileged location to observe the GC), the CTAO will have access to the full gamma-ray sky. Being, in general, the GC a compelling target for gamma-ray studies, the CTAO has also planned an extensive survey of hundreds of hours dedicated specifically to the GC and the Galactic Plane region~\cite{Acharyya_2021, 2019scta.book.....C, 2024JCAP...10..081A}. Making use of this survey, we define our Region of Interest (ROI) as a region of $7^\circ \times 7^\circ$ centered on the GC.

This work explores the projected sensitivity to a DM signal, focusing especially on retrieving information on the innermost DM profile. Starting from the CTA Consortium paper on DM sensitivity prospects in the GC~\cite{Acharyya_2021}, we update the results on the projected $\langle \sigma v \rangle$ constraints with the new CTAO Instrument Response Functions (IRFs) for the Alpha configuration, by including the possibility of having a DM spike around the SMBH Sgr~A* while we investigate possible degeneracies and correlations with the central source, HESS~J1745-290. In addition to studying the sensitivity prospects of the CTAO to a DM signal in the GC, we develop a novel approach to set constraints directly on the DM density profile. The second part of this work is a follow-up to our previous work~\cite{2023JCAP...11..063Z}, where we set upper limits on the DM density based on available H.E.S.S. data. Here, we make predictions for the CTAO, proposing a new analysis strategy based on extracting the normalization of the DM signal (under the assumption of a given annihilation cross-section) with a set of rings surrounding the inner $\sim 500$ pc of the GC, in an attempt to recover information on the DM density profile directly without the need to assume a certain DM spatial template.

This paper is organized as follows: in section~\ref{sec:gamma_ray_emission} we describe the expected gamma-ray signal coming from the GC, introducing the DM annihilation flux and discussing different Galactic DM density profiles, as well as the astrophysical emission components; in section~\ref{sec:observation_setup} we introduce the observation strategy, the mock data simulation and our data analysis methodology; in section~\ref{sec:results} we present the projected constraints from the CTAO on the annihilation cross-section $\langle \sigma v \rangle$ parameter and the expected spatial sensitivity of the CTAO to test different DM density profiles. Finally, in section~\ref{sec:conclusions} we present our conclusions.

\section{Gamma-Ray Emission in the GC}
\label{sec:gamma_ray_emission}

\begin{figure}[t!] 
  \centering 
    \includegraphics[width=0.5\textwidth]{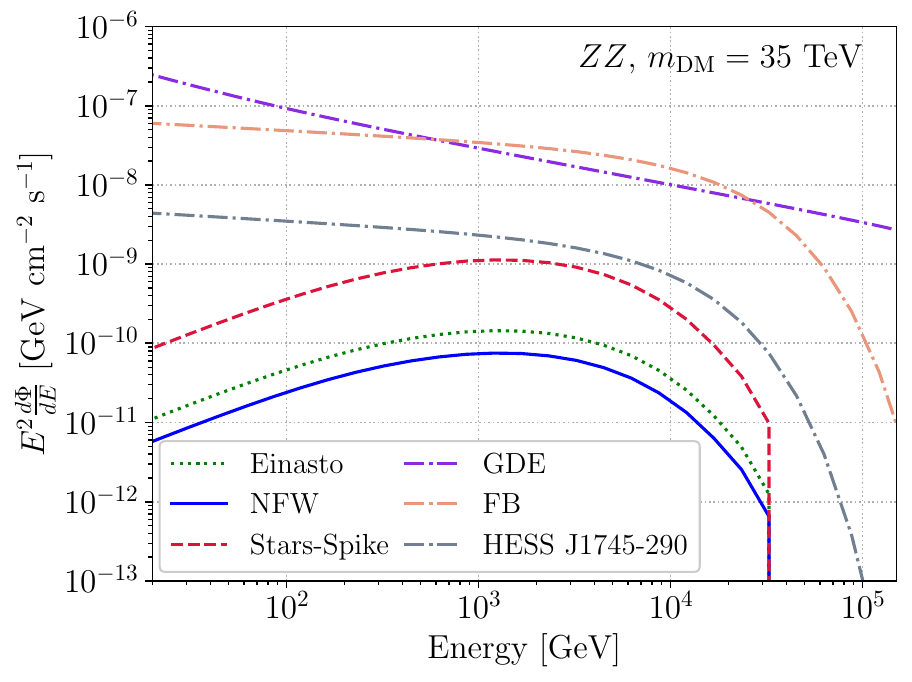}
    \caption{Spectra of the different emission components considered in this work, integrated over the total ROI of $7^\circ\times7^\circ$ centered on the GC. The dot-dashed lines correspond to the astrophysical emission: the GDE (purple), FB (orange) and the source HESS~J1745-290 (grey). We also show the corresponding spectra of a DM annihilation signal from a DM particle of $m_\mathrm{DM} = 35$ TeV annihilating in the $ZZ$ channel following an Einasto (green dotted line), NFW (solid blue line) and Stars-Spike (red dashed line).}
\label{fig:Spectra_Flux_Models} 
\end{figure}

In this section, we introduce and describe the different emission components to model our ROI, defined as $7^\circ \times 7^\circ$ centered on the GC. We first present the DM-induced emission, with an in-depth review of the inner DM density profiles. Then, we introduce the expected astrophysical emission that we take as background: the Galactic diffuse emission (GDE), Fermi Bubbles (FB) and the resolved individual sources. For easy comparison and overview, in figure~\ref{fig:Spectra_Flux_Models} we show the spectra of each of the models presented in this section, integrated over the ROI.

\subsection{DM Annihilation Emission}
\label{sec:DM_emission}

Assuming the standard velocity-independent annihilation cross-section, the differential gamma-ray flux created by DM annihilation of Majorana WIMP particles is given by \cite{Bertone:2004pz}:

\begin{equation}
  \frac{d \Phi_{\mathrm{DM}}}{d E}= \langle\sigma v\rangle \sum_{i}^{\mathrm {channels }} \frac{\mathrm{BR}_{i}}{2}  \frac{d N_{i}}{d E}  \frac{ J(\Delta \Omega)}{4 \pi m_{\mathrm{DM}}^{2}}
\label{eq:flux_DM} 
\end{equation}

The summation runs over the different annihilation channels (i.e., the SM particle created after the DM annihilation), with a given branching ratio $\mathrm{BR}_i$ that, in general, is model-dependent. These branching ratios are defined such that $\sum_{i}^{\mathrm{channels}} \mathrm{BR}_i = 1$, with $\langle \sigma v \rangle$ being the thermally averaged total annihilation cross-section. In our case, we focus on the gamma rays produced by a model-independent approach (i.e., assuming no specific DM particle model, setting $\mathrm{BR}=1$ for each channel $i$), focusing on the $\tau^+\tau^-$, $b\bar{b}$, and $ZZ$ annihilation channels. From the different options, the $ZZ$ channel with a DM particle of mass $\sim 35$ TeV is especially relevant for the GC, since it gives the best fit to the central source HESS~J1745-290 (see ref.~\cite{2023JCAP...11..063Z} and appendix~\ref{ap:HESS_J1745-290_fit}). We explore this possibility, among others, in section~\ref{sec:spatial_sens_rings}. 

These highly energetic SM particles, created at the source, after propagating, decaying, or hadronizing, produce secondary particles in the form of, for instance, charged and neutral CRs, neutrinos and gamma rays. Focusing on the latter, $\frac{d N_{i}}{d E}$ is the differential number of prompt gamma-ray photons and needs to be estimated using simulation software. For this work, we base the computation of $\frac{d N_{i}}{d E}$ on \texttt{PPPC4DMID} \cite{Cirelli_2011, Ciafaloni2010}. Finally, $m_\mathrm{DM}$ is the mass of the DM particle, and $J(\Delta \Omega)$ is the J-factor, the overall normalization of the DM signal. It is an astrophysical parameter, dependent on the target observed, and is given by the integral, along the line of sight $l(\hat{\theta})$, of the DM density profile squared $\rho_\mathrm{DM}$ for a given integration angle $\alpha_{\mathrm{int}}$:

\begin{equation}
    J(\Delta \Omega)= \int_{\Delta \Omega(\alpha_{\mathrm{int}})} \mathrm{d} \Omega \int_{l(\hat{\theta})_{\min }}^{l(\hat{\theta})_{\max }} \rho^{2}_{\mathrm{DM}}[r(l)] d l(\hat{\theta})
\label{eq:JFactor}
\end{equation}

The proportionality of the DM spectrum to the J-factor highlights the importance of the accurate modeling of the DM density profile. This is crucial to predict the expected flux, as the J-factor contains all the information regarding both the morphology of the signal and the overall normalization in the whole ROI, especially given that a template analysis relies heavily on the correct modeling of the different signals. Since the inner DM density profile is subject to large uncertainties, we make use of a wide range of profiles that are allowed by the current observations \cite{2015A&A...578A..14C, 2017MNRAS.465...76M, 2019JCAP...03..033B, 2023JCAP...11..063Z, 2024A&A...692A.242G, 2018A&A...619A..46L}, but, as it will be explained later, these profiles can span up to $\sim 7$ orders of magnitude in the milliparsec scale. To assess the challenge that the determination of the DM density profile poses to the estimation of the DM annihilation flux, we develop two complementary analysis approaches. First, in section~\ref{sec:sigmav_results}, we follow the standard method in the literature, where we assume different DM density profiles to compute the sensitivity prospects of the CTAO to such a signal in our ROI. Secondly, in section~\ref{sec:spatial_sens_rings}, we adopt a template-agnostic method, where we divide the ROI into different rings and estimate the J-factor in each one of them, trying to recover information on the distribution of the signal assuming a fixed DM annihilation channel and cross-section. The different profiles that we consider are detailed in the following section.

\subsubsection{The Inner Galactic DM Density Profile}
\label{sec:the_inner_galactic_DM_profile}

One of the most important elements of our analysis is the Galactic DM density profile, since the J-factor (eq.~\ref{eq:JFactor}) is the overall normalization of the DM signal and describes its spatial distribution. However, in the GC, there is still room to fit a wide range of models for the inner DM profile. In general, simulations cannot reach sub-kiloparsec scales (within $\lesssim 500$ pc) and, therefore, the DM density profiles are not precisely described, resulting in the appearance of artificial cores in the profile \cite{2014MNRAS.437..415D}. On the other hand, observations of the Galactic rotation curve can only reach up to distances of 1-2 kpc from the GC \cite{2019JCAP...03..033B, 2021PDU....3200826B, 2015A&A...578A..14C}. Besides the rotation curve, there are constraints from observations of several stars orbiting the SMBH Sgr~A* at the milliparsec scale, namely the S stars \cite{2023JCAP...11..063Z, 2024A&A...692A.242G, 2018A&A...619A..46L}. Thanks to these observations, upper limits are obtained on the maximum extended mass—i.e., not in the form of compact objects— inside their orbits. In general, given these studies, the MW halo is better determined and described at higher distances, but it is significantly uncertain at the pc scale.

Given that an important part of this work focuses on the spatial extent and shape of the inner Galactic DM density profile, we stress that the position of the center of the DM distribution should coincide with the center of the gravitational potential, Sgr~A*. Thus, all of the profiles presented in this work are centered in HESS~J1745-290 $(l,b) = (359.945^\circ, -0.044^\circ)$ \cite{2009A&A...503..817A, 2016Natur.531..476H, 2018A&A...612A...1H}, consistent with the position of Sgr~A*~\cite{2023AJ....165...49G, 2018A&A...612A...1H, 2010MNRAS.402.1877A}, and not in $(0^\circ,0^\circ)$ as it is usually assumed in most previous works. Note that this difference might not be relevant for other gamma-ray observatories, which usually have a broader point-spread function (PSF), or in the case of benchmark NFW or Burkert~\cite{Burkert:1995yz} profiles. However, as said before, it is relevant if we consider a DM spike given its bright and concentrated expected emission. Under these circumstances, for the CTAO, it can be a resolvable feature, as the PSF of the CTAO is approximately a factor of two smaller at $E \sim 10 $ TeV than the current generation of IACTs, and reaches $0.02^\circ$ at best \cite{cherenkov_telescope_array_observatory_2021_5499840}. Not taking this into account can artificially break some degeneracies and correlations present in the GC, in particular related to the HESS~J1745-290 source.

With this information, one strategy to address this problem is to directly extrapolate the profiles extracted at larger scales. One option is to consider DM-only N-body simulations, which favor cuspy profiles, in the form of the Einasto \cite{1965TrAlm...5...87E} and the Navarro-Frenk-White (NFW) \cite{1996ApJ...462..563N, 1997ApJ...490..493N} profiles:

\begin{equation}
\rho_{\mathrm{DM}}^\mathrm{NFW} (r) = \frac{\rho_s}{\left(\frac{r}{r_s}\right) \left(1 + \frac{r}{r_s}\right)^{2}}
\label{eq:NFW}
\end{equation}

\begin{equation}
\rho_{\mathrm{DM}}^\mathrm{Ein} (r) = \rho_s \exp{\frac{-2}{\alpha} \left[ \left( \frac{r}{r_s} \right)^\alpha - 1 \right]} 
\label{eq:Einasto}
\end{equation}

\noindent where $\rho_s$ is the overall normalization of the profile, $r_s$ is the scale radius and $\alpha$ is the parameter that controls the slope of the Einasto profile. To maintain a general perspective and, also, to be compatible with the observations, we fix $\rho_s$ in all profiles such that the local DM density value is $\rho_\odot = \rho_\mathrm{DM}(R_\odot) = 0.4  \,  \mathrm{GeV  \,  cm^{-3}}$ \cite{2021PDU....3200826B}, with $R_\odot = 8.277  \,  \mathrm{kpc}$ \cite{2022A&A...657L..12G}. As for the rest of the parameters, we take $r_s = 20 \, \mathrm{kpc}$ for both profiles \cite{2021PDU....3200826B}, and $\alpha = 0.17$ \cite{Acharyya_2021}. 

Another option is to follow hydrodynamical simulations, in which the extra baryonic component added can enhance the gravitational potential in the Galactic bulge, thereby contracting the DM density profile even further \cite{2020MNRAS.494.4291C}. Also, baryonic feedback from supernovae and star formation can dilute the DM density and create a core at the center. This second effect is more relevant in dwarf galaxies, known as the cusp-core problem \cite{2021Galax...9..123D}. In the case of more massive galaxies, like the MW, from an observational perspective, this effect is still under debate \cite{2019JCAP...03..033B, 2021PDU....3200826B} and no final conclusion has been reached. To encapsulate these differences in the inner shape of the profile, we use a generalized NFW (gNFW) profile:

\begin{equation}
\rho_{\mathrm{DM}}^\mathrm{gNFW} (r) = \frac{\rho_s}{\left(\frac{r}{r_s}\right)^{\gamma} \left(1 + \frac{r}{r_s}\right)^{3-\gamma}}
\label{eq:NFW_generalized}
\end{equation}

\noindent where the $\gamma$ parameter regulates the inner slope of the profile, usually ranging from 0 to 1.5 \cite{2016PhRvD..94l1301G, 2021PDU....3200826B, 2017MNRAS.465...76M}, and with $\gamma=1$ corresponding to the standard NFW profile. For this profile, we also fix the local DM density at $\rho_\odot = 0.4  \,  \mathrm{GeV  \, cm^{-3}}$ and $r_\mathrm{s} = 20$ kpc, consistent with observations \cite{2021PDU....3200826B}. These profiles do not cover the entire range of cuspy DM density profiles, as even cuspier profiles, in the form of DM spikes, are allowed by the observations. We review this scenario in the next section~\ref{sec:DM_spikes}.

\begin{figure}[t!] 
  \centering 
    \includegraphics[width=0.49\textwidth]{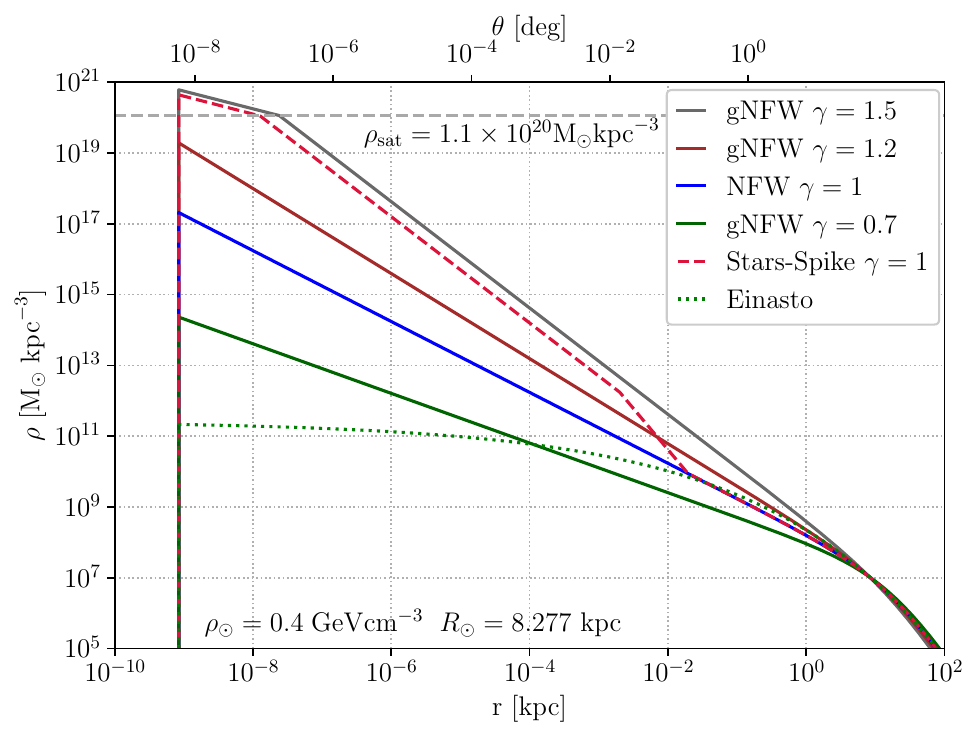}
    \includegraphics[width=0.49\textwidth]{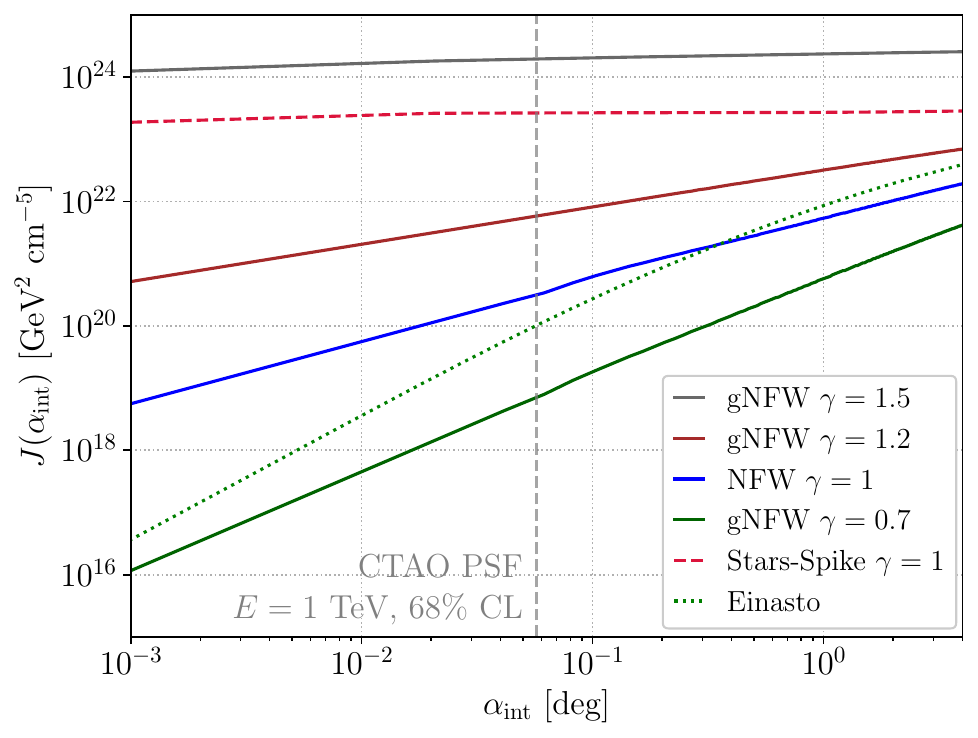}
    \caption{Left panel: Set of Galactic DM density profiles allowed by observations from spiked and cuspy profiles to cored: gNFW $\gamma = 1.5$ (solid grey line), gNFW $\gamma = 1.2$ (solid brown line), NFW $\gamma = 1$ (solid blue line), gNFW $\gamma = 0.7$ (solid green line), Stars-Spike (dashed red line) and Einasto (dotted green line). We also indicate the saturation factor $\rho_\mathrm{sat}$ (horizontal dashed line) for a DM particle with $m_\mathrm{DM} = 35$ TeV and the thermal relic annihilation cross-section. Right panel: integrated J-factors $J(\alpha_\mathrm{int})$ as a function of the integration angle $\alpha_\mathrm{int}$ for the same profiles as the left panel. The vertical dashed grey line marks the CTAO angular resolution at 1 TeV with $68\%$ containment.}
\label{fig:DM_profiles} 
\end{figure}

For all of these profiles, because we assume DM is made of annihilating WIMPs, a maximum value is set by the DM annihilation inside the profile. This leads to a central plateau, which can be approximated as $\rho_{\mathrm{sat}}= m_{\mathrm{DM}} / (t_{\mathrm{BH}} \langle\sigma v\rangle)$, where $t_{\mathrm{BH}} \sim 10$ Gyr is the age of Sgr~A*~\cite{2024MNRAS.528L.122C}. The plateau can be affected by the DM particle orbits. If we allow anisotropies in the velocity distribution, the saturation factor becomes $\rho_{\mathrm{sat}}(r) = m_{\mathrm{DM}} / (t_{\mathrm{BH}} \langle\sigma v\rangle) (\frac{r}{R_{\mathrm{sat}}})^{-1/2}$ \cite{2008PhRvD..78h3506V}, with $R_{\mathrm{sat}}$ defined so that $\rho_{\mathrm{DM}} (R_{\mathrm{sat}}) = m_{\mathrm{DM}} / (t_{\mathrm{BH}} \langle\sigma v\rangle)$.

\begin{figure}[t!] 
  \centering 
    \includegraphics[width=1.00\textwidth]{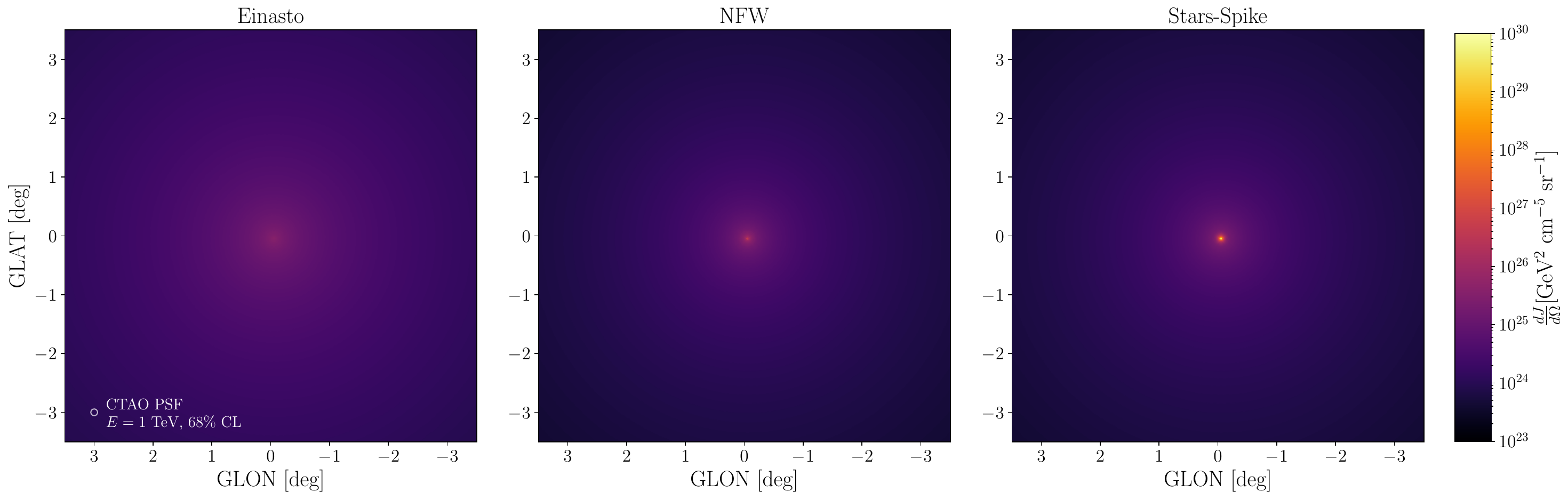}
    \caption{Differential J-factor $dJ/d\Omega$ maps of the Einasto (first panel), NFW (second panel) and Stars-Spike (third panel) used in this work for the total ROI. The white circle in the first panel represents the angular resolution of the CTAO at 1 TeV with a $68\%$ containment. These maps have been created with \texttt{CLUMPY}~\cite{2012CoPhC.183..656C, 2016CoPhC.200..336B, 2019CoPhC.235..336H}.}
\label{fig:Jfactor_maps} 
\end{figure}

Figure~\ref{fig:DM_profiles} shows a wide range of Galactic DM density profiles, from spiked (see section~\ref{sec:DM_spikes}) and cuspy to cored profiles. All profiles shown are allowed by the current observations. Note that, despite the uncertainty in the inner parsecs, all of them converge to the same profile at $r\gtrsim 2 \, \mathrm{kpc}$, as measured by observations. In the right panel of the same Figure, we show the corresponding integrated J-factors, as a function of the integration angle $\alpha_\mathrm{int}$, along with the PSF of the CTAO in the vertical dashed line. Finally, in figure~\ref{fig:Spectra_Flux_Models} we show the spectra, integrated over our ROI, of a DM annihilation signal from particles of $m_\mathrm{DM} = 35$ TeV in the $ZZ$ channel following an Einasto (dotted green line) and NFW (solid blue) profiles. Also, in figure~\ref{fig:Jfactor_maps}, we show in the first and second panels the Einasto and NFW differential J-factor $dJ/d\Omega$ maps, created with the publicly available code \texttt{CLUMPY}~\cite{2012CoPhC.183..656C, 2016CoPhC.200..336B, 2019CoPhC.235..336H}.

\subsubsection{DM Spikes}
\label{sec:DM_spikes}

Another way of predicting the inner DM density profile is by making assumptions on the growth of the SMBH Sgr~A* and the external profile, given by a gNFW (eq.~\ref{eq:NFW_generalized}). More specifically, under these three assumptions: 1) Sgr~A* has always been positioned in the center of the MW, 2) with an adiabatic growth (considerably slower than the typical timescales of the region), and 3) with no major mergers since the last $\sim 10$ Gyr. Then, a considerable enhancement of the DM density profile is created in the form of an Adiabatic Spike \cite{PhysRevLett.83.1719, Sadeghian2013} or a Stars-Spike \cite{2025PhRvD.112d3537B, 2025arXiv251113858L, 2008PhRvD..78h3506V, doi:10.1142/S0217732305017391}.

In both cases, the spike is present in the inner parsecs, increasing the slope $\gamma$ of the gNFW to a steeper inner slope of $\gamma_\mathrm{sp} = (9-2\gamma)/(4-\gamma)$\footnote{Note that for the typical values of $\gamma \in [0,1.5]$, the corresponding slopes are $\gamma_\mathrm{sp}\in [2.25,2.40]$}. This change in slope modifies the inner profile to $\rho_{\mathrm{sp}}(r) = \rho_{\mathrm{R}}(1-\frac{2 R_{\mathrm{S}}}{r})^3 (\frac{r}{R_{\mathrm{sp}}})^{-\gamma_{\mathrm{sp}}}$; where $\rho_{\mathrm{R}} = \rho_{\mathrm{gNFW}} (R_{\mathrm{sp}})$, $R_\mathrm{S}$ is the Schwarzschild radius and $R_{\mathrm{sp}}$ is the spike radius, given by $R_{\mathrm{sp}} = \alpha_{\gamma} r_{s} (M_{\mathrm{BH}}/ (\rho_s r_{s}^3))^{(1/(3- \gamma))}$. To calculate the spike radius, we adopt the mass of Sgr~A* as $M_\mathrm{BH} = 4.297\times10^6 \, \mathrm{M}_\odot$ \cite{GRAVITY_2021}, and $\alpha_\gamma$ is a normalization parameter computed numerically \cite{PhysRevLett.83.1719}. Note that the size and peak of the spike depend only on the external gNFW profile and its slope $\gamma$, so, from now on, we refer to $\gamma$ of the gNFW profile to define the spiked profiles. In general, for the case of the MW, the radius of the spike is typically $R_\mathrm{sp} \simeq 20$-$30$ pc for an NFW profile. This formalism assumes that the SMBH is Schwarzschild; therefore, no spin is considered. Nonetheless, it is accepted that Sgr~A* should be a rotating SMBH \cite{akiyama2022first, Event_Horizon_Telescope_Collaboration_2022_VI}. Including a Kerr BH in the computation enhances the J-factors only by a factor $\sim 2$ \cite{Ferrer2017}. Thus, for simplicity, we restrict ourselves to the non-rotating case.

It is important to state that, given the current H.E.S.S. observations of the Sgr~A* region (associated with the source HESS~J1745-290 \cite{2016Natur.531..476H}), the Adiabatic Spike profile overshoots the data under the assumption of the thermal relic, ruling out this profile for the GC \cite{2023JCAP...11..063Z}. From a theory-independent view, relaxing the assumption of WIMP annihilation, constraints on the extended mass exist from the precession of the S stars' orbits around Sgr~A* \cite{2023JCAP...11..063Z, 2024A&A...692A.242G, 2018A&A...619A..46L}. With these constraints on the extended mass inside the S stars' orbits, there is a limit that all DM density profiles cannot exceed. In this case, the Adiabatic Spike profile can be ruled out if the external gNFW profile has a $\gamma \gtrsim 0.6 \text{-} 0.8$ \cite{2023JCAP...11..063Z}, although the new results~\cite{2024A&A...692A.242G} on the extended mass inside the S2 orbit set a better upper limit, thus constraining the profiles from $\gamma=0.6$ to 0.4 at $1\sigma$ CL. Given these caveats, it is important to state that the Adiabatic Spike formalism is an ideal case that does not take into account baryonic feedback \cite{2008PhRvD..78h3506V, doi:10.1142/S0217732305017391, 2026PhRvD.113d3043S} nor the possible formation and evolution history of Sgr~A*~\cite{2025PhRvD.112d3537B, 2025arXiv251113858L}. This more realistic scenario is what we refer to as the Stars-Spike.

The interactions between the DM particles and the stars in the bulge cause the dynamical heating of DM particles, which increases their velocities and pushes them towards orbits at larger radii, and, as a consequence, the spike is flattened \cite{2008PhRvD..78h3506V, doi:10.1142/S0217732305017391, 2026PhRvD.113d3043S}\footnote{A recent study shows that at the inner $\sim 0.1$ pc this process may not be so relevant \cite{2026arXiv260613761K}, although the behavior at higher radii ($\sim 10 \, \mathrm{pc}$) is still under debate.}. The DM density profile is the same as given by the Adiabatic Spike up to the radius of influence of Sgr~A* ($R_\mathrm{b} \simeq 2 \, \mathrm{pc}$), where the slope is lowered from $\gamma_\mathrm{sp}$ to $\gamma_\mathrm{star} = 1.5$. As for the Adiabatic Spike, the Stars-Spike profile is identical to the gNFW profile outside the spike radius $R_\mathrm{sp}$. The profile is described by the formula:

\begin{equation}
  \rho (r) = 
     \begin{cases}
       0 & r < 2R_{\mathrm{S}}\\
        m_{\mathrm{DM}} / (t_{\mathrm{BH}} \langle\sigma v\rangle) (\frac{r}{R_{\mathrm{sat}}})^{-1/2} &  2R_{\mathrm{S}} \leq r \leq R_{\mathrm{sat}}\\
       \rho_\mathrm{b} (\frac{r}{R_\mathrm{b}})^{-3/2}  &  R_{\mathrm{sat}} \leq r \leq R_{\mathrm{b}}\\
      \frac{\rho_{\mathrm{sp}}(r) \rho_{\mathrm{sat}}(r)}{\rho_{\mathrm{sp}}(r) + \rho_{\mathrm{sat}}(r)}  & R_{\mathrm{b}} \leq r \leq R_{\mathrm{sp}}\\ 
       \rho_{\mathrm{halo}} (r) & r \geq R_{\mathrm{sp}}\\
     \end{cases}
  \label{eq:Stars_spike}
\end{equation}

\noindent where $\rho_\mathrm{b} = \frac{\rho_{\mathrm{sp}}(R_{\mathrm{b}}) \rho_{\mathrm{sat}}(R_{\mathrm{b}})}{\rho_{\mathrm{sp}}(R_{\mathrm{b}}) + \rho_{\mathrm{sat}}(R_{\mathrm{b}})}$.

Regarding the H.E.S.S. data of the source HESS~J1745-290, the maximum J-factor allowed corresponds to a Stars-Spike over a gNFW profile with $\gamma \lesssim 0.8$ \cite{2023JCAP...11..063Z}, although this constraint depends on the background emission assumed. Therefore, to remain conservative, we use the overall gNFW with $\gamma = 1$ as the benchmark Stars-Spike profile. On the other hand, we find that this profile is compatible with the constraints from S-stars observations~\cite{2023JCAP...11..063Z, 2024A&A...692A.242G}. In the left panel of figure~\ref{fig:DM_profiles}, we show the Stars-Spike DM density profile (dashed red line) for the case of $\gamma = 1$, and, in the right panel, the corresponding integrated J-factor. For a comparison of the emission with other profiles, we show as the dashed red line in figure~\ref{fig:Spectra_Flux_Models} the corresponding spectra (assuming $m_\mathrm{DM} = 35$ TeV and the $ZZ$ annihilation channel), and, in figure~\ref{fig:Jfactor_maps}, we show in the third panel the Stars-Spike differential J-factor $dJ/d\Omega$ map. We can see that, depending on the underlying DM density profile, the expected DM-induced gamma-ray emission in the GC could present a diffuse-like distribution, a concentrated (NFW) or a point-like (Stars-Spike) one, yielding different sensitivities and impacting the degeneracies with the astrophysical emission components.

\subsection{Astrophysical Emission Components}
\label{sec:AE_models}

To model this region, we use state-of-the-art templates to describe the different gamma-ray emission components in our ROI, defined as a region of $7^\circ\times7^\circ$ centered on the GC. From the observations of the GC by different collaborations, we take the H.E.S.S. data as a baseline for the individual sources, as it corresponds to the observations with the highest statistics due to its location in the southern hemisphere, allowing H.E.S.S. to observe the GC with more favorable zenith angles than other gamma-ray telescopes \cite{2009A&A...503..817A, 2016Natur.531..476H, 2018A&A...612A...9H}.

In this work, we use templates that are defined both spectrally and spatially. Regarding diffuse emissions components, we can distinguish the GDE, the FB, and the focus of this work, the DM annihilation emission. Regarding the detected individual sources in the GC, we follow the masking scheme from \cite{Acharyya_2021}, paying special attention to HESS~J1745-290, spatially coincident with Sgr~A* and, also, the peak of the DM density profile. Because of this, we will later see (section~\ref{sec:sigmav_results}) how sensitive our results are to the masking/modeling of this source. In the following, we summarize the characteristics of all of them, where in figure~\ref{fig:Spectra_Flux_Models}, we show the fluxes corresponding to all of the models.

\subsection{Galactic Diffuse Emission}
\label{sec:GDE}

The GDE is an extended emission, present throughout the Galaxy, produced by CRs confined by the Galactic magnetic field. These CRs interact with the interstellar medium and radiation fields (mainly via Inverse Compton, pion decay and Bremsstrahlung), producing gamma rays that can dominate the rest of the gamma-ray diffuse emission. We base the modeling of the GDE on the $\gamma-$optimized Max model \cite{Luque:2022buq}, computed with the \texttt{DRAGON2} code \cite{Evoli_2017,Evoli:2017vim}. This model features a radial dependence on the diffusion coefficient, resulting in an emission that follows \textit{Fermi}-LAT data observed in the GC at lower energies~\cite{Gaggero:2014xla} and, at higher energies, the observed H.E.S.S. emission in the Ridge region \cite{2017PhRvL.119c1101G}. In figure~\ref{fig:Spectra_Flux_Models}, we show in the dot-dashed purple line the GDE spectrum expected from the GC, integrated over our ROI. 

\subsection{Fermi Bubbles}
\label{sec:Fermi_Bubbles}

The FB constitute a diffuse emission that extends up to high latitudes $\sim 50^\circ$ in the Galaxy~\cite{2014ApJ...793...64A, 2010ApJ...724.1044S}. Being a bright source at those latitudes, their spectral and spatial emission has been widely studied due to their unknown origin. Focusing on the GC, the FB are more difficult both to detect and to model, primarily due to the presence of other astrophysical emissions on the Galactic Plane. For this emission component, we use the spatial template presented in \cite{2019A&A...625A.110H}, constructed using {\it Fermi}-LAT data. This template is consistent with the H.E.S.S. estimate of the FB emission in the GC \cite{2021arXiv210810028M} and it has been used for the CTAO Galactic Plane Survey Consortium paper~\cite{2024JCAP...10..081A}. The spectral emission is modeled as a power-law with an exponential cutoff:

\begin{equation}
    \frac{d\Phi}{dE} = \Phi_0 \left(\frac{E}{1 \, \mathrm{GeV}}\right)^{-\Gamma} \mathrm{e}^{-(E/E_\mathrm{cutoff})}
\label{eq:flux_PowerLaw_ExpCutoff}
\end{equation}

Here, the spectral index is $\Gamma = 2.13$, the cutoff energy $E_\mathrm{cutoff} = 20$ TeV and the overall flux normalization is $\Phi_0 = 3.09 \times 10^{-7} \, \mathrm{GeV}^{-1} \mathrm{cm}^{-2} \mathrm{s}^{-1}$. Although we adopt this spectral model for the FB emission, we note that the cutoff has only been observed at higher latitudes. At the latitudes considered in this work, no cutoff has been clearly detected, likely due to the presence of other astrophysical emissions in the region. In figure~\ref{fig:Spectra_Flux_Models}, we show the predicted FB spectrum (dot-dashed orange line) integrated over our ROI.

\subsection{Sources}
\label{sec:Sources}

Regarding the localized sources, two extended sources have been detected, namely HESS J1745-303 (observed by H.E.S.S.~\cite{2008A&A...483..509A}, possibly related to a supernova remnant) and HESS J1746-308 (H.E.S.S.~\cite{2018A&A...612A...1H}, with no clear association); and three point sources G0.9+0.1 or HESS J1747-281 (H.E.S.S.~\cite{2018A&A...612A...9H}, MAGIC~\cite{2020A&A...642A.190M}, VERITAS~\cite{2021ApJ...913..115A}, associated with a supernova remnant hosting a pulsar wind nebula in its core), HESS J1741-302 (H.E.S.S.~\cite{2018A&A...612A..13H}, with no clear association), and HESS~J1745-290 (H.E.S.S.~\cite{2009A&A...503..817A, 2016Natur.531..476H}, MAGIC~\cite{2020A&A...642A.190M}, VERITAS~\cite{2021ApJ...913..115A}), spatially consistent with the SMBH Sgr~A*. There is a possible fourth point source (also observed by H.E.S.S.~\cite{2018A&A...612A...9H}, MAGIC~\cite{2020A&A...642A.190M} and VERITAS~\cite{2021ApJ...913..115A}), named the Arc or HESS J1746-285, very close to HESS~J1745-290. However, given its faintness and location in the GC Ridge, there are uncertainties over the amount of emission attributed to it. The location of these sources is depicted in the top left panel of figure~\ref{fig:Spatial_Map_Counts}.

A standard way to treat the localized sources in the analysis of this region is to mask them. In this way, we minimize their contribution to the overall flux without the need to characterize (spectrally and spatially) each source. This approach, however, comes at the cost of leaving a small portion of the ROI unused in the analysis. In most cases, it does not represent a problem, but if a particular source is in a crucial location, such as where it is expected to be the peak of the DM emission, masking it limits the capabilities of the analysis. In this work, the masking scheme is based on the CTA Consortium paper~\cite{Acharyya_2021}, in which all detected sources are masked with an energy-independent mask with a radius of $0.3^\circ$ for point sources and $0.6^\circ$ for extended sources. With this scheme, which exceeds the PSF of the CTAO by a factor of a few, we assume that no leakage is produced from the source to outside the mask, and, therefore, we do not include the masked sources in the analysis\footnote{This value is chosen by the $68\%$ containment radius at $\sim 20$ GeV, at the energy where the worst angular resolution is expected for CTAO. Compared to the value at $1$ TeV, it is $\sim 6$ times the $68\%$ containment radius. Therefore, we estimate this approach to be conservative.}.

However, since this work aims to study the spatial morphology of the DM emission, we need to pay special attention to the point source HESS~J1745-290~\cite{2016Natur.531..476H}. This source is spatially consistent with the SMBH Sgr~A*, and therefore, masking such a region can prevent us from obtaining relevant information regarding the inner part of the Galactic DM density profile. Because of this, we discuss in depth in appendix~\ref{ap:energy_dependent_mask_UL} how the masking scheme for HESS~J1745-290 can affect the results. Interestingly, the nature of this source is still unknown, as it could be associated with the SMBH Sgr~A* \cite{2016Natur.531..476H, 2019ApJ...879....6R, 2026arXiv260904051C}, a bright pulsar candidate~\cite{2006MNRAS.367..937W}, or with a DM origin \cite{2023JCAP...11..063Z, 2013JCAP...04..051C, 2012PhRvD..86j3506C, 2016PhRvD..94l1301G}. When included in the analysis, we model HESS~J1745-290 following a conservative phenomenological approach, based on the results reported by H.E.S.S. \cite{2016Natur.531..476H}. This corresponds to a disk spatial template of uniform brightness with a radius of $\alpha = 0.11^\circ$, the same region as the flux reported by H.E.S.S.\footnote{Although this source is reported to be a point-like source~\cite{2010MNRAS.402.1877A, 2016Natur.531..476H, 2026A&A...709A..96H}, we choose this spatial model as the H.E.S.S. spectrum of the central source is extracted from a circular region with this size~\cite{2016Natur.531..476H, 2009A&A...503..817A, 2018A&A...612A...1H}.}. For the spectral emission, the modeling from H.E.S.S. observations corresponds to a power-law with an exponential cutoff (eq.~\ref{eq:flux_PowerLaw_ExpCutoff}), with the following parameters: $\Gamma = 2.14$, $E_\mathrm{cutoff} = 10.7$ TeV and the normalization $\Phi_0 = 2.55 \times 10^{-15} \, \mathrm{GeV}^{-1} \mathrm{cm}^{-2} \mathrm{s}^{-1}$ \cite{2016Natur.531..476H}. In figure~\ref{fig:Spectra_Flux_Models}, we show the HESS~J1745-290 spectrum (dot-dashed grey line) compared with the rest of the sources.

It is important to state that the GC is likely to host more sources whose detection has eluded us with the current IACTs, and even fainter sources below the detection threshold of the CTAO could populate the region. The cumulative emission from these sub-threshold sources is challenging to model, and can contribute to the overall diffuse emission in the ROI, possibly affecting the DM constraints \cite{Acharyya_2021}. Therefore, for simplicity, we do not take them into account and consider only the already detected sources in our analysis.

\section{Simulation Setup and Data Analysis Methodology}
\label{sec:observation_setup}

\begin{figure}[t!] 
  \centering 
    \includegraphics[width=1.00\textwidth]{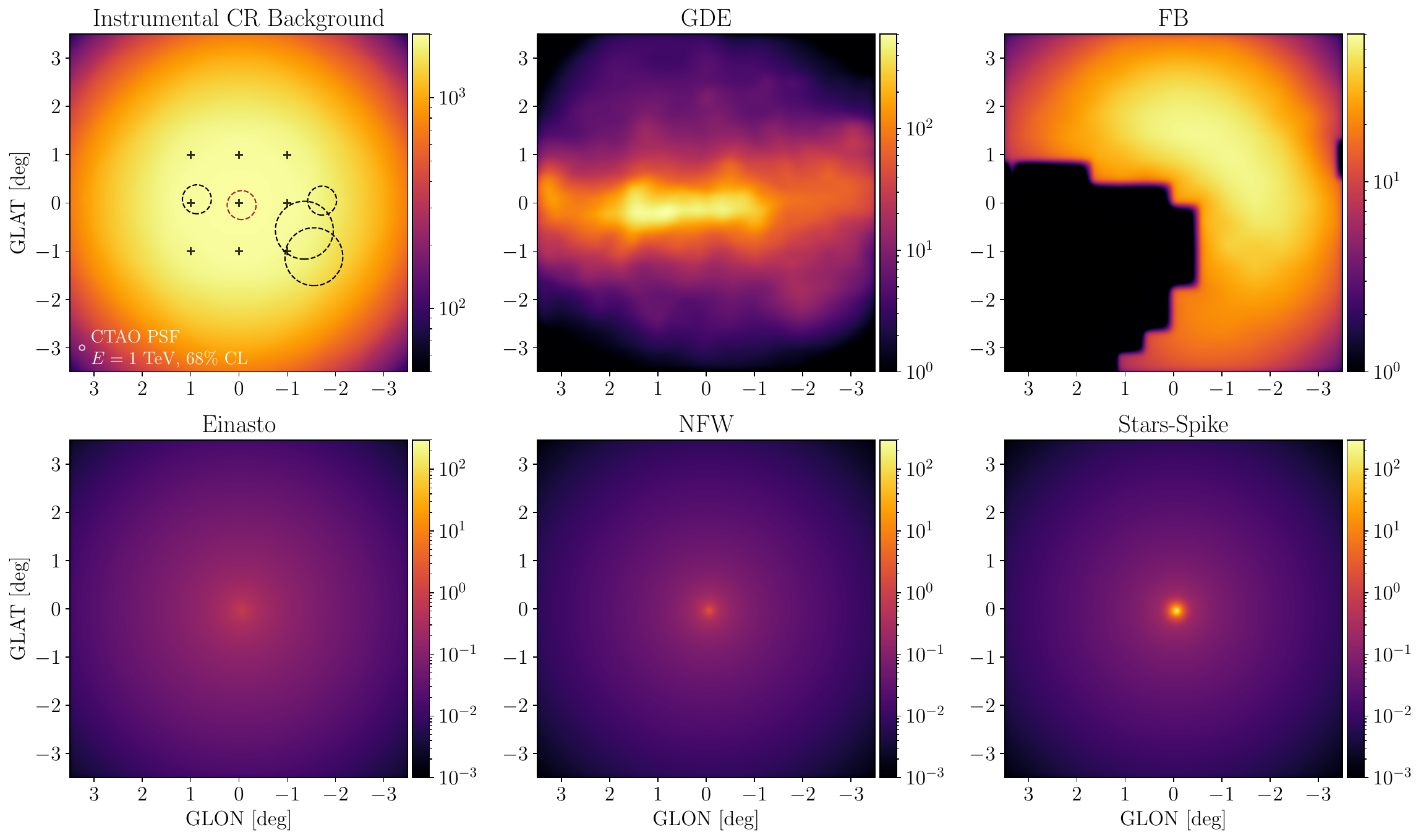}
    \caption{Expected observed gamma-ray count maps (integrated over all energy bins) of the different models considered in this work: the instrumental CR background (upper left panel), the GDE $\gamma$-Max Optimized model~\cite{Luque:2022buq} (upper center panel), the FB~\cite{2019A&A...625A.110H} (upper right panel), and the DM annihilation signal following the Einasto (lower left panel), NFW (lower center panel) and Stars-Spike profiles (lower right panel). The DM annihilation signal corresponds to a DM particle of $m_\mathrm{DM} = 35$ TeV annihilating in the $ZZ$ channel. Also, in the first panel, we represent with the black crosses the 9 pointings of the simulated observation, the mask of the different sources (dashed black circles) and HESS~J1745-290 (dashed red circle), and the angular resolution of the CTAO at 1 TeV with a $68\%$ containment ($0.057^\circ$) with the white circle at the bottom left.}
\label{fig:Spatial_Map_Counts} 
\end{figure}

The GC is one of the main targets planned for CTAO observations \cite{2019scta.book.....C, Acharyya_2021, 2024JCAP...10..081A}, which is expected to surpass previous surveys in sensitivity and exposure made by current-generation IACTs. To be consistent with the Consortium paper~\cite{Acharyya_2021}, we make use of the same observation strategy, with a total observation time of 525 h. Using the Southern Array, this pointing scheme exploits the large CTAO FoV to cover an ROI of approximately $7^\circ \times 7^\circ$ centered on the GC through nine evenly distributed pointings ($l = 0^\circ, \pm1^\circ$ and $b = 0^\circ, \pm1^\circ$). In the first panel of figure~\ref{fig:Spatial_Map_Counts}, we show with black crosses the chosen pointing strategy and also the masks (red circle for HESS~J1745-290 and grey circles for the rest) applied to the sources listed in section~\ref{sec:Sources}.

As the CTAO is under construction, we present in this work the sensitivity prospects of the CTAO to mock data from simulated observations of the survey defined above. All our simulations, data analysis and statistical treatment are based on the publicly available package \texttt{gammapy} (version 1.2) \cite{2023A&A...678A.157D}. For this work, we make use of the public CTAO IRFs prod5-IRFs (v0.1) for the Southern Array in the Alpha configuration\footnote{More specifically, the IRFs chosen are the \texttt{Prod5-South-20deg-AverageAz-14MSTs37SSTs.180000s-v0.1}, corresponding to an average zenith angle of $20^\circ$. The IRFs are publicly available on the CTAO website~\cite{cherenkov_telescope_array_observatory_2021_5499840}.}. This implies a direct update from the previous results obtained in \cite{Acharyya_2021}, where the authors used an older version of the IRFs (version \texttt{prod3b-v1}). Besides the effective area, PSF, FoV and energy resolution, we need to include in our analysis the imprint that CRs leave in the detector after reaching the atmosphere, which is generally the dominating contribution in all energy bins. Modeled from Monte Carlo simulations of CR showers and encoded in the IRFs, the instrumental CR background is also simulated in the mock data. As for the binning of this simulation, we chose 20 energy bins logarithmically spaced from 20 GeV and 150 TeV, and an angular binning of $0.02^\circ$. In the first panel of figure~\ref{fig:Spatial_Map_Counts}, we show the expected instrumental CR background counts (summed over all energy bins) for the CTAO observation of the GC. We note that we use a different binning definition than the CTA Consortium paper~\cite{Acharyya_2021}: for the angular bins, we have a smaller binning of $0.02^\circ$ compared to theirs of $0.1^\circ$; and, for the energy bins, we define 20 bins, while the CTA Consortium paper analysis has 55 energy bins from 30 GeV to 100 TeV.

To obtain realistic gamma-ray mock data, we need to convolve the models presented in the previous section with the mentioned CTAO IRFs~\cite{cherenkov_telescope_array_observatory_2021_5499840}. The mock dataset is simulated by sampling, in each energy and spatial bin, counts from a Poisson distribution function whose mean is defined by the expected number of counts derived from each of the models considered. With this, the total counts are given by the summation over all of the models. In the second and third panels in figure~\ref{fig:Spatial_Map_Counts}, we show the expected simulated counts (summed over all energy bins) of the GDE and FB. In the second row of the same Figure, we show the corresponding counts for a DM signal (with $m_\mathrm{DM} = 35 \, \mathrm{TeV}$ and $ZZ$ channel) following the Einasto profile (fourth panel of the Figure), NFW (fifth panel) and the Stars-Spike profile (last panel). On a final note, comparing the lower row with the J-factor maps (figure~\ref{fig:Jfactor_maps}), we can clearly notice the effect of the CTAO PSF for the case of the stars-spike profile, with the emission in the gamma-ray counts map appearing more diluted.

Given the Poissonian nature of the simulation of the mock data, in order to determine the statistical uncertainty of the estimated parameters, $\mathcal{O}(100)$ of mock simulations must be performed \cite{CTAConsortium:2023yak, 2026arXiv260504890Z}. For each of the relevant parameters, with all of the simulations, we can build a histogram of the fitted values to verify convergence and estimate statistical uncertainties. This first approach is used for the first part of our analysis, the estimation of the $95\%$ projected upper limits on $\langle \sigma v \rangle$. In appendix~\ref{ap:poissonian_uncertainties}, we show the convergence of the histograms and likelihood curves created by the related Poissonian noise. This approach is, however, extremely computationally expensive, especially given the number of free parameters involved. Because of this, in the second approach, which focuses on fitting the spatial DM emission per ring, we decide to use a single representative dataset, since the number of free parameters scales with the number of rings considered. Called the Asimov dataset, it is constructed by setting the mock data to the predicted counts~\cite{2011EPJC...71.1554C, Acharyya_2021}. With this selection, these final Asimov results must be understood as the ideal sensitivity of the CTAO assuming the minimum Poissonian noise in the data, in the sense that it corresponds to the ideal case that would come with an unlimited amount of observation time, as the representation of the average from the 100 Poisson realizations~\cite{2011EPJC...71.1554C}. We have verified that replacing the Asimov dataset with the 100 Poisson realizations leads to compatible results and uncertainties, confirming that the Asimov case provides a representative estimate of the expected sensitivity.

\subsection{Data Analysis}
\label{sec:Data_Analysis}

In this work, we base the data analysis on the standard likelihood analysis method, in which the likelihood is defined according to Poissonian statistics as:

\begin{equation}
    \mathcal{L}(\mu | n) = \prod_{i,j} e^{-\mu_{i,j}} \frac{\mu_{i,j}^{n_{i,j}}}{n_{i,j}!} 
    \label{eq:formula_likelihood_general} \rm{,}
\end{equation}

\noindent where $\mu_{i,j}$ are the predicted counts from the theoretical models to be tested, $n_{i,j}$ are the observed (mock) data counts, and $i$ and $j$ indices correspond to the energy and spatial bins, respectively. The predicted counts $\mu$ are composed of different templates, usually by a signal template (the DM $\mu^\mathrm{DM}$) and a set of background components $\{ \mu^\mathrm{bkg} \}$. In our case, we consider as backgrounds the instrumental CR background and the rest of the astrophysical emission components introduced in section~\ref{sec:AE_models}\footnote{In most of the analyses presented in this work, the source HESS~J1745-290 is either masked and not included in the analysis or treated as an astrophysical background signal. Nevertheless, we specify in each case how this source is treated, both in the mock data and in the fitted models.}. When fitting the models to the mock data, we leave the normalization $\theta^i$ of each emission component free, such that the total predicted counts are given by $\mu_{i,j} = \theta^\mathrm{DM}\mu_{i,j}^\mathrm{DM} + \sum_X \theta^\mathrm{X}\mu_{i,j}^\mathrm{X}$, where $X$ runs over the selected background models. A second free parameter, the index $\Gamma^X$, is only added to the background templates, and it refers to the overall index of the spectral shape of the emission. For example, in the case of the FB and the source HESS~J1745-290, it corresponds to the spectral index $\Gamma^X$ of the power-law with exponential cutoff (eq.~\ref{eq:flux_PowerLaw_ExpCutoff}). As for the instrumental CR background and the GDE, we can also define this parameter as the overall tilt of the spectrum, where $\Gamma^X = 0$ corresponds to the original spectral model.

In the case of the DM template, the normalization parameter $\theta^\mathrm{DM}$ is directly proportional to the annihilation cross-section through the thermal relic $\langle \sigma v \rangle = \theta^\mathrm{DM}\langle \sigma v \rangle_\mathrm{th}$ when estimating upper limits to the total DM signal. However, when we focus on recovering the J-factor per ring, this normalization parameter is directly the J-factor defined in the same angular region $J(\Delta \Omega)$. This reflects the very well-known degeneracy between $\langle \sigma v \rangle$ and $J(\Delta \Omega)$, but note that the physical meanings of the two parameters are completely different, as the J-factor contains the morphology of the emission and depends on the galactocentric distance, whereas the annihilation cross-section is a constant parameter that regulates the overall normalization of the emission. When discussing the results, we directly refer to those two parameters $\langle \sigma v \rangle$ and $J(\Delta \Omega)$ instead.

From the likelihood, we can define a test statistic (TS) to verify the detection significance of the different scenarios considered. Following Wilks' theorem, the statistical significance $\sigma$ is derived from the TS obtained by comparing the maximum-likelihood fits under the signal-plus-background and null hypotheses \cite{2015APh....62..165C}:

\begin{equation}
   \mathrm{TS} = -2 \log{\frac{\mathcal{L}_{\mathrm{null}}(\mu(\theta^\mathrm{DM}=0;  \hat{\hat{\theta}}^\mathrm{bkg}, \hat{\hat{\Gamma}}^\mathrm{bkg})| n)}{\mathcal{L}_{\mathrm{best-fit}}(\mu(\hat{\theta^\mathrm{DM}};  \hat{\theta}^\mathrm{bkg}, \hat{\Gamma}^\mathrm{bkg})| n)}} \simeq \sigma^2
    \label{eq:TS_detection}
\end{equation}

\noindent where $\mathcal{L}_{\mathrm{null}}(\mu(\theta^\mathrm{DM}=0;  \hat{\hat{\theta}}^\mathrm{bkg}, \hat{\hat{\Gamma}}^\mathrm{bkg})|n)$ is the maximized likelihood corresponding to the null hypothesis, with $\hat{\hat{\theta}}^\mathrm{bkg}$ and $\hat{\hat{\Gamma}}^\mathrm{bkg}$ being its best fit background parameters;\linebreak $\mathcal{L}_{\mathrm{best-fit}}(\mu(\hat{\theta^\mathrm{DM}};  \hat{\theta}^\mathrm{bkg}, \hat{\Gamma}^\mathrm{bkg})| n)$ is the best-fit likelihood for the signal+bkg hypothesis, and $\hat{\theta^\mathrm{DM}}$, $\hat{\theta}^\mathrm{bkg}$ and $\hat{\Gamma}^\mathrm{bkg}$ are its best-fit parameters. 

In the case of non-detection, we can derive the $95\%$ CL projected upper limits on $\theta^\mathrm{DM}$. Assuming that the TS follows a one-sided $\chi^2$ distribution with one degree of freedom, the $95\%$ CL upper limit is obtained when the log-likelihood increases by 2.71 relative to the best fit~\cite{2015APh....62..165C}:

\begin{equation}
   2.71 = -2 \log{\frac{\mathcal{L}(\mu(\theta^\mathrm{DM}_{95\%}; \theta^\mathrm{bkg}_{95\%}, \Gamma^\mathrm{bkg}_{95\%})| n)}{\mathcal{L}_{\mathrm{best-fit}}(\mu(\hat{\theta^\mathrm{DM}};  \hat{\theta}^\mathrm{bkg}, \hat{\Gamma}^\mathrm{bkg})| n)}} 
    \label{eq:TS_95_upper_limits}
\end{equation}

\noindent where, $\mathcal{L}(\mu(\theta^\mathrm{DM}_{95\%}; \theta^\mathrm{bkg}_{95\%}, \Gamma^\mathrm{bkg}_{95\%})| n)$ is the maximized likelihood where the $95\%$ CL upper limits on $\theta^\mathrm{DM}_{95\%}$ are sampled, regardless of whether the parameter $\theta^\mathrm{DM}$ represents $\langle \sigma v \rangle$ or the J-factor.

\subsection{Expected Spectral Constraints}
\label{sec:analysis_sigmav}

In this Section, we describe the procedure used to estimate the projected upper limits on the annihilation cross section $\langle \sigma v \rangle$. Compared to the CTA Consortium paper~\cite{Acharyya_2021}, we include four main updates. Firstly, we base the analysis on the latest CTAO IRFs prod5-IRFs (v0.1)~\cite{cherenkov_telescope_array_observatory_2021_5499840}. Secondly, our projected constraints are computed for three different DM density profiles, which feature distinct behaviors in the GC (section~\ref{sec:the_inner_galactic_DM_profile}): the Einasto, NFW, and the novelty of the DM spike Stars-Spike. Note that these profiles are centered at the position of Sgr~A* instead of the GC coordinates $l = 0^\circ, \, b=0^\circ$, as assumed in the CTA Consortium paper. Moreover, motivated by previous studies, besides computing the constraints for the $b\bar{b}$ and $\tau^+\tau^-$ channels, we extend the constraints to the $ZZ$ channel. Finally, we carry out a dedicated in-depth study of the impact of the treatment of the central source HESS~J1745-290.

In order to extract the upper limits on the annihilation cross section in the absence of a detection, we include in the mock dataset the instrumental CR background, the GDE and the FB. Regarding the sources in our ROI, we mask them following the scheme explained above, but with two different approaches regarding the source HESS~J1745-290. Because this source is spatially consistent with Sgr~A* and the peak of the DM density profile, masking it removes information about where the signal reaches its maximum in the innermost region of the GC, which is the main focus of this study. 

Therefore, we apply two complementary methods: 1) apply a constant mask to HESS~J1745-290, the central source; and 2) use template-fitting, leaving it unmasked (and simulating it as explained in section~\ref{sec:Sources}). To further explore the impact of the treatment of HESS~J1745-290 in our results, in appendix~\ref{ap:energy_dependent_mask_UL} we present an in-depth discussion on how the projected limits change when using different masking schemes (constant, energy-dependent, or unmasked) and including/excluding HESS~J1745-290 in the mock data or fitted models. As for the fitted models considered here, we choose the same ones used in the mock data, plus the DM annihilation template (with the chosen DM density profile, annihilation channel and DM mass for each case). We sample the DM mass at 13 logarithmically spaced values between 50 GeV and 100 TeV\footnote{Note that the mass of the $Z$ boson is higher than 50 GeV, so, for kinematic reasons, no gamma rays are produced for the first DM mass value in the $ZZ$ channel compared to the other channels.}. As specified in section~\ref{sec:Sources}, the adopted masks have a radius of $0.3^\circ$ for point sources and $0.6^\circ$ for extended sources. Unless otherwise specified, we assume that after masking the individual sources, no leakage is produced from the sources. The results of this study are shown in section~\ref{sec:sigmav_results}.

\subsection{Expected Morphological Constraints}
\label{sec:analysis_rings}

In the second part of our analysis, we present a novel approach to test different DM density profiles and recover information on the spatial distribution of the signal, without assuming a particular DM density profile or a model-dependent template. With this approach, we aim to improve the results obtained in our previous study by analyzing published H.E.S.S. data~\cite{2023JCAP...11..063Z}, and obtain constraints that are complementary to Galactic rotation-curve measurements and simulations.

The basic idea is to divide our ROI into 10 circular regions (1 inner circle and 9 rings), in each of which we define a flat J-factor template, encoding the normalization of the potential DM signal. Combining the 10 circular regions, the spatial distribution of the DM signal can be recovered up to approximately 500 pc. The ring size has been optimized to contain enough gamma-ray counts to fit and to be small enough so as not to lose discrimination power. We recall that, as we have specified in section~\ref{sec:DM_emission}, we take Sgr~A* as the minimum of the Galactic gravitational potential, so we center the DM density profile at its location. We take this position to be located in the central source HESS~J1745-290~\cite{2009A&A...503..817A, 2016Natur.531..476H}, consistent with the position of Sgr~A* \cite{2023AJ....165...49G, 2018A&A...612A...1H, 2010MNRAS.402.1877A}.

\begin{figure}[t!] 
  \centering 
    \includegraphics[width=0.49\textwidth]{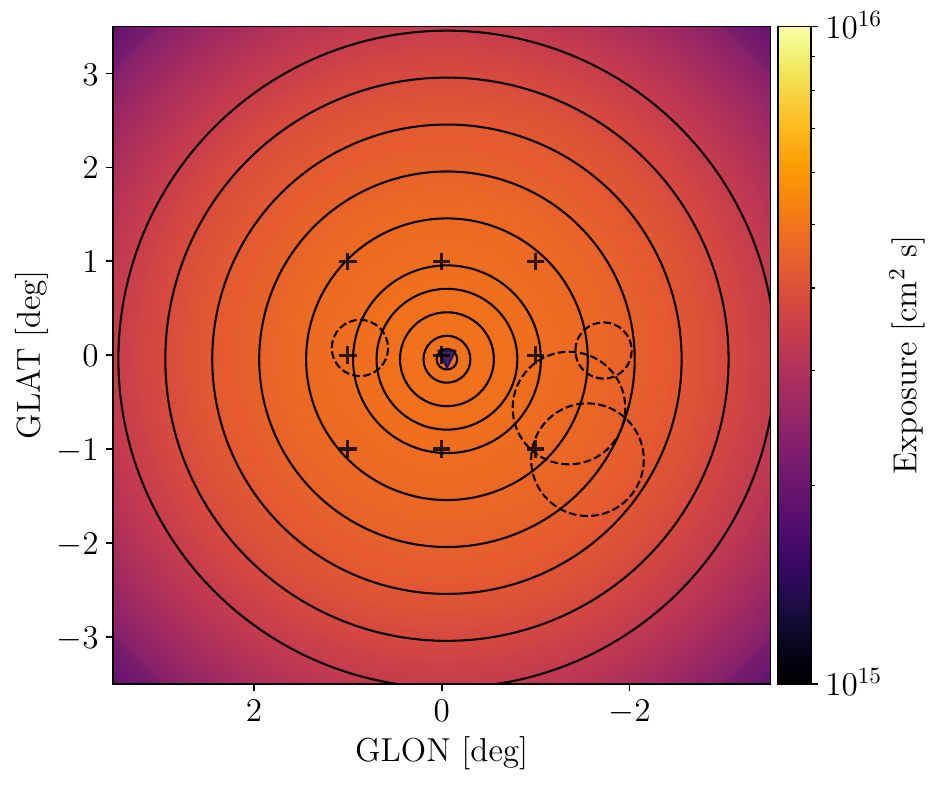}
    \caption{Rings distribution (black circles) and exposure map of the simulated observation, where the black crosses correspond to the 9 pointings of the survey and the dashed black circles are the sources masked for this part of the analysis. Note that the source HESS~J1745-290 is not masked for this second analysis. The rings are centered in Sgr~A*, represented by the blue triangle.}
\label{fig:rings_representation} 
\end{figure}

Taking all this into account, we define the inner rings with a distance of $0.25^\circ$ between them, since near the peak there are more DM counts and small rings contain enough statistics; and $0.50^\circ$ in the outskirts, where the expected J-factor is flatter and fewer DM counts are present, therefore, a larger region is needed. However, given that the central circle is spatially coincident with HESS~J1745-290, to better treat the degeneracies, it is defined by the extension of the signal ($\theta \simeq 0.11^\circ$). Thus, the final boundaries of the 10 circular regions are: $0.11^\circ$, $0.25^\circ$, $0.50^\circ$, $0.75^\circ$, $1.00^\circ$, $1.50^\circ$, $2.00^\circ$, $2.50^\circ$, $3.00^\circ$ and $3.50^\circ$, being all of them centered on the HESS~J1745-290 source. In figure~\ref{fig:rings_representation}, we show the exposure map of our simulated observation and the distribution of the different circular regions (black circles), pointings of the simulated observation (black crosses), and the sources masked for this part of the analysis (dashed black circles). Note that the source HESS~J1745-290, marked with a blue triangle, is not masked.

Given the intrinsic degeneracy of the DM flux normalization, we choose as a benchmark for the spectral emission the thermal relic cross-section $\langle \sigma v \rangle_\mathrm{th} = 2.2 \times 10 ^{-26} \mathrm{cm^{3} s^{-1}}$~\cite{2012PhRvD..86b3506S} and the $ZZ$ annihilation channel. Note that constraints for another particular value of $\langle \sigma v \rangle$ can be obtained by simply rescaling the results presented, but we choose this value as it recovers the correct DM relic abundance for the TeV mass scale~\cite{2012PhRvD..86b3506S}.

We build the dataset using only conventional astrophysics templates, as we base the mock-data simulation on models that mimic the observed emission in the GC—i.e., the GDE, FB, the HESS~J1745-290 and the instrumental CR background. To analyze this scenario properly, we explore two possible interpretations of the same dataset, as an attempt to remain agnostic about the origin of the emission. More specifically, it is directly related to the nature of the source HESS~J1745-290, as it is still unknown how much of the signal observed in the source (coincident spatially with Sgr~A*) has an astrophysical origin or if it is DM-induced from the peak of a cuspy or spiked DM density profile. In the first case, A, we assume the extreme case in which $100\%$ of the emission of the source HESS~J1745-290 is of DM origin, motivated by our previous work~\cite{2023JCAP...11..063Z}. As shown in appendix~\ref{ap:HESS_J1745-290_fit}, this hypothesis is favored when we compare the fit to the emission from HESS~J1745-290 under astrophysical-only and astrophysical-plus-DM scenarios, with the fit favoring the inclusion of a DM component with $m_\mathrm{DM} = 35$ TeV annihilating into the $ZZ$ channel over the pure astrophysical model. Interestingly, the fitted J-factor is $4.5 \pm 1.2 \times 10^{23} \, \mathrm{GeV^2 \, cm^{-5}}$ within the inner $\theta < 0.11 ^\circ$ of the GC, coincident with a Stars-Spike profile with $\gamma \sim 1-1.1$. In case B, instead, we assume that the source HESS~J1745-290 has an astrophysical origin, possibly related to Sgr~A*. As there is no explicit DM signal in our assumptions, we expect to obtain only upper limits on the J-factor and, thus, on the DM density profile. In appendix~\ref{ap:consistency_HESS}, we show that all of the simulated data in each of the cases considered are consistent with the current H.E.S.S. observations of the GC.

\section{Results}
\label{sec:results}

With the methodology detailed in sections~\ref{sec:analysis_sigmav} and \ref{sec:analysis_rings}, here we present the corresponding results for both of our analyses.

\subsection{Upper Limits on the DM Annihilation Cross-Section}
\label{sec:sigmav_results}

Regarding the fit convergence, in all our computations, the rest of the free parameters —i.e., the normalizations $\theta^X$ and indices $\Gamma^X$ from the astrophysical emission templates— are recovered within the estimated uncertainties. In appendix~\ref{ap:poissonian_uncertainties}, we show the convergence across 100 realizations of each simulated sky configuration, and also how the annihilation cross-section $\langle \sigma v \rangle$ projected upper limits (and the related $1\sigma$ and $2\sigma$ statistical uncertainties) are computed from the 100 realizations.

\begin{figure}[t!] 
  \centering 
    \includegraphics[width=0.49\textwidth]{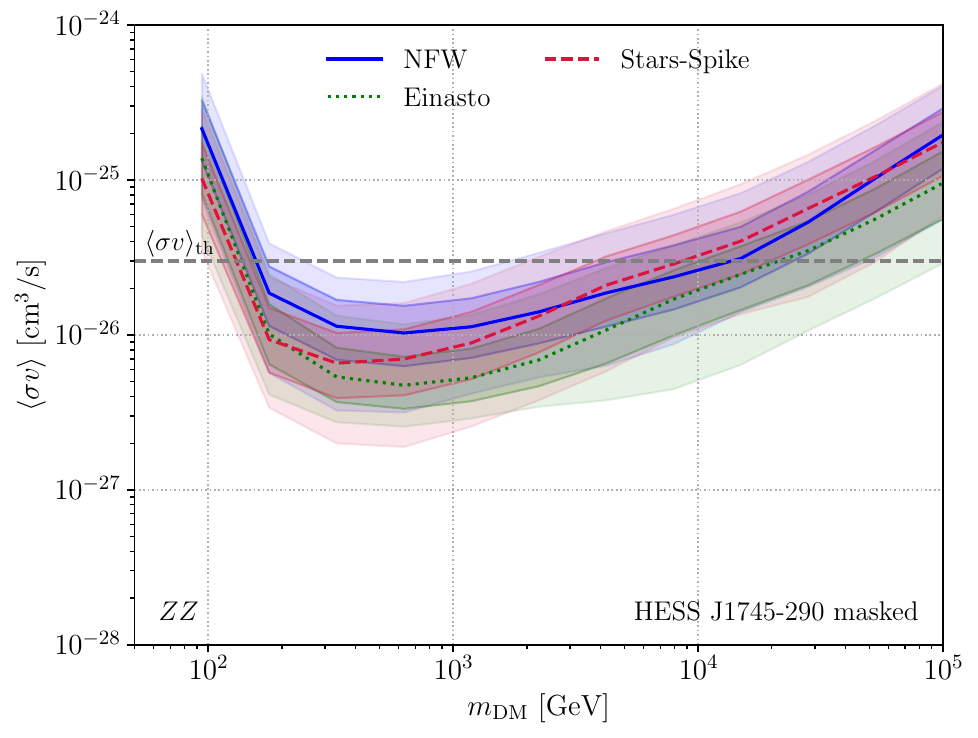}
    \includegraphics[width=0.49\textwidth]{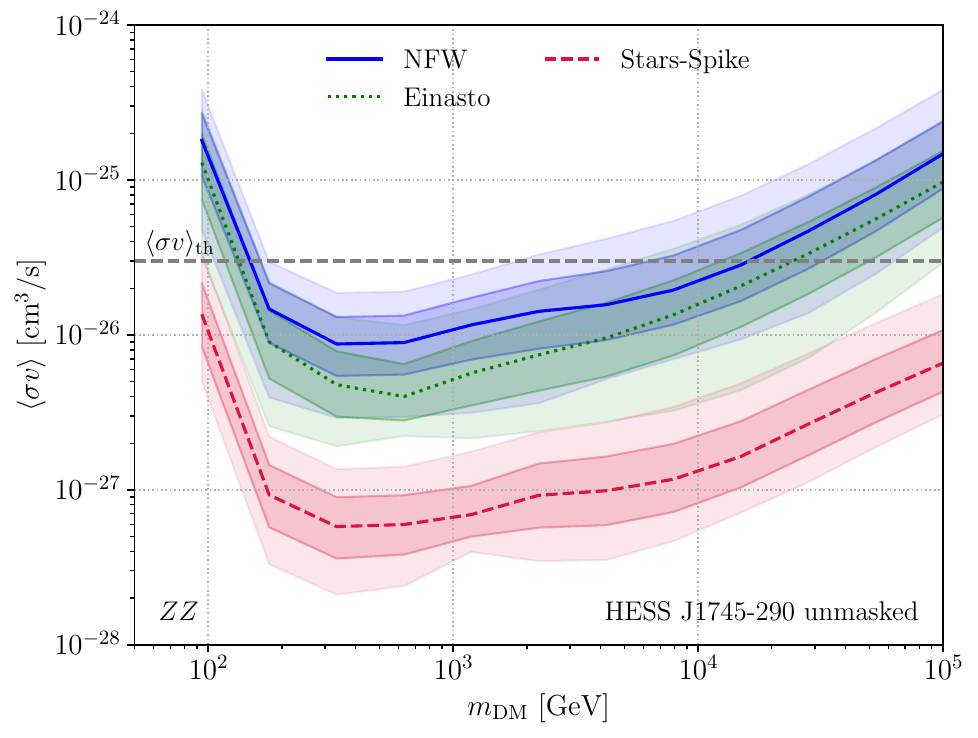}
    \caption{$95 \%$ CL projected upper limits on the annihilation cross-section $\langle \sigma v \rangle$ for the $ZZ$ annihilation channel and the different DM density profiles considered in this work, including the $1\sigma$ and $2\sigma$ statistical uncertainty bands (appendix~\ref{ap:poissonian_uncertainties}). We show how the upper limits change when applying a constant mask HESS~J1745-290 (left panel), in comparison with unmasking and fitting the source (right panel). Similar results for the $\tau^+ \tau^-$ and $b\bar{b}$ channels are shown in appendix~\ref{ap:tau_b_UL}.}
\label{fig:Z_UL_sigmav} 
\end{figure}

In the left panel of figure~\ref{fig:Z_UL_sigmav}, we show the expected annihilation cross-section $\langle \sigma v \rangle$ upper limits in the approach of masking all of the sources for the $ZZ$ annihilation channel (for the $\tau^+\tau^-$ and $b\bar{b}$ channels, see appendix~\ref{ap:tau_b_UL}). We do so for the different DM density profiles considered in this work (section~\ref{sec:the_inner_galactic_DM_profile}) and show their $1\sigma$ and $2\sigma$ statistical uncertainty bands (appendix~\ref{ap:poissonian_uncertainties}).

Applying a constant mask of $0.3^\circ$ on HESS~J1745-290 yields the most conservative results. On the other hand, template-fitting the central source—i.e., unmasking HESS~J1745-290 and adding its template as another model to fit with its two free parameters (normalization and spectral index)— allows us to include in our ROI the peak of the DM density profile and set more stringent constraints. In the right panel of figure~\ref{fig:Z_UL_sigmav}, we show how the expected upper limits change with unmasking and fitting the source HESS~J1745-290. As seen in this Figure, unmasking yields more stringent constraints than applying a constant mask, especially under the assumption of a spiked profile such as the Stars-Spike, whose projected constraints are improved by one order of magnitude and rule out the thermal WIMP parameter space for this profile. For the other considered profiles, only a mild sensitivity gain is achieved, lower than a factor of two. Independently of the central mask and the annihilation channel, the constraints can exclude thermal WIMPs from $m_\mathrm{DM} \sim $ 100 GeV to 40 TeV, yielding very competitive constraints. For an in-depth discussion regarding the impact of the masking/unmasking of the central source, see appendix~\ref{ap:energy_dependent_mask_UL}.

The template-fitting approach relies on the spectral and spatial model for the central source, which is a phenomenological template affected by observational uncertainties, and might not represent the source completely accurately. An intermediate approach is to create an energy-dependent mask around HESS~J1745-290, defined by the PSF of the CTAO at each energy bin. This still allows us to be agnostic about the source, while thanks to the angular sensitivity of the CTAO, we can use a smaller mask at higher energies and observe a larger region of the inner DM density profile, thus improving the projected constraints. In appendix~\ref{ap:energy_dependent_mask_UL}, we show the results of such an analysis, with an in-depth discussion on how the constraints are affected by the leakage of counts outside the different masks adopted, and include a comparison between the three approaches presented. We find that, for spiked profiles, if the central source is masked with a constant radius of $0.3^\circ$, the projected upper limits are insensitive to the inclusion of the central source in the mock data and fitted models. However, when using the energy-dependent mask, the results are sensitive to the treatment of the source at high DM masses but provide better constraints, although the unmasked approach is the most constraining.

\subsection{Upper Limits on the DM Spatial Morphology}
\label{sec:spatial_sens_rings}

In this Section, we present the expected sensitivity of the CTAO to DM density profiles, following the procedure presented in section~\ref{sec:analysis_rings}, indeed, without the need to assume a specific DM spatial template. We recall that the DM masses chosen for this analysis are in the TeV range, for which we set the thermal relic cross-section to the more precise value of $\langle \sigma v \rangle_\mathrm{th} = 2.2 \times 10^{-26} \, \mathrm{cm^3 s^{-1}}$ \cite{2012PhRvD..86b3506S}. Note that constraints for another particular value of $\langle \sigma v \rangle$ can be obtained by simply rescaling the results presented in this Section. In all of the Figures, for rings with $\mathrm{TS} \geq 25$, we show the fitted value with its $2\sigma$ error bars, while for lower-significance bins we report the $95 \%$ confidence-level expected upper limits.

We recall that we only consider conventional astrophysics in the mock data (instrumental CR background, the GDE, the FB and the HESS~J1745-290 source), as no explicit DM signal is injected. The main difference between cases A and B is the interpretation of the central source HESS~J1745-290. In the following, we describe our results for Case A (section~\ref{sec:case_A}), where it is considered as a DM signal. For Case B, where the HESS~J1745-290 source is considered as an astrophysical source, see appendix~\ref{ap:case_B}. Finally, we have verified with the same methodology that, by including an NFW signal in the mock data, we are able to reproduce upper limits that are consistent with the injected DM profile. For the sake of clarity and conciseness for the reader, we do not show the results of this analysis.

\subsubsection{HESS~J1745-290 as DM Signal: Case A}
\label{sec:case_A}

In this case, we interpret the emission from HESS~J1745-290 as DM, so the model from section~\ref{sec:Sources} is not included in the fit, but it is interpreted as a DM signal in terms of the ring-fitted J-factors. The other emission components (GDE, FB and instrumental CR background) are included in the mock and in the fitted models. Regarding the spectral fits, we assume $ZZ$ annihilation channel, the thermal relic $\langle \sigma v \rangle_{\mathrm{th}}$, and $m_\mathrm{DM} = 35 \, \mathrm{TeV}$, motivated by the results of our previous analysis~\cite{2023JCAP...11..063Z} and appendix~\ref{ap:HESS_J1745-290_fit}. Note that there is an obvious degeneracy in the overall normalization of the astrophysical background in the source HESS~J1745-290 and the DM normalization, i.e., the J-factor in the inner rings. So, to see how much the results are affected by this assumption, we divide Case A into two cases. The first, A1, assumes that no renormalization of any background is needed—i.e., the fitted parameters are the normalization and the index of the spectrum, as in the rest of this work. A2 is designed so that the GDE normalization is allowed to use different free normalization and index parameters within the central source's ROI (also coincident with the first angular bin $\theta \le 0.11^\circ$). In this second subcase, the fitted values better reproduce the observed flux by H.E.S.S. \cite{2009A&A...503..817A, 2016Natur.531..476H, 2023JCAP...11..063Z} and, besides, the residuals of the fit are reduced for the central source. For a summary of the models used, see table~\ref{tab:caseA_spatial_new}.

\begin{table}[t!]
\begin{center}
\begin{tabular}{|cc|c|c|}
\hline
\multicolumn{2}{|c|}{}                                                                                                                                                                                             & \textbf{Case A1}                                                                      & \textbf{Case A2}                                                                      \\ \hline \hline
\multicolumn{1}{|c|}{\multirow{4}{*}{\textbf{\begin{tabular}[c]{@{}c@{}}Mock\\ data\end{tabular}}}}     & \textbf{DM signal}                                                                                       & Not included                                                                                     & Not included                                                                                     \\ \cline{2-4} 
\multicolumn{1}{|c|}{}                                                                                  & \textbf{Central source}                                                                                  & \begin{tabular}[c]{@{}c@{}}HESS\\ J1745-290\end{tabular}                              & \begin{tabular}[c]{@{}c@{}}HESS\\ J1745-290\end{tabular}                              \\ \cline{2-4} 
\multicolumn{1}{|c|}{}                                                                                  & \multirow{2}{*}{\textbf{\begin{tabular}[c]{@{}c@{}}Diffuse emission\\ \& instrumental bkg\end{tabular}}} & \multirow{2}{*}{Included}                                                         & \multirow{2}{*}{Included}                                                         \\
\multicolumn{1}{|c|}{}                                                                                  &                                                                                                          &                                                                                       &                                                                                       \\ \hline \hline
\multicolumn{1}{|c|}{\multirow{4}{*}{\textbf{\begin{tabular}[c]{@{}c@{}}Fitted\\ models\end{tabular}}}} & \textbf{DM model}                                                                                        & \begin{tabular}[c]{@{}c@{}}Concentric rings\\ $m_\mathrm{DM} = 35$ TeV\end{tabular} & \begin{tabular}[c]{@{}c@{}}Concentric rings\\ $m_\mathrm{DM} = 35$ TeV\end{tabular} \\ \cline{2-4} 
\multicolumn{1}{|c|}{}                                                                                  & \textbf{Central source}                                                                                  & \begin{tabular}[c]{@{}c@{}}GDE \\ + DM (central circle)\end{tabular}                                                                    & \begin{tabular}[c]{@{}c@{}}GDE free norm \\ + DM (central circle)\end{tabular}              \\ \cline{2-4} 
\multicolumn{1}{|c|}{}                                                                                  & \multirow{2}{*}{\textbf{\begin{tabular}[c]{@{}c@{}}Diffuse emission\\ \& instrumental bkg\end{tabular}}} & \multirow{2}{*}{Background}                                                           & \multirow{2}{*}{Background}                                                           \\
\multicolumn{1}{|c|}{}                                                                                  &                                                                                                          &                                                                                       &                                                                                       \\ \hline
\end{tabular}
\caption{Main characteristics of cases A1 and A2. For the models used to simulate the mock dataset, DM signal refers to the inclusion of a DM emission in the form of any of the profiles presented in section~\ref{sec:DM_emission}, Central Source to the emission from HESS~J1745-290 as described in section~\ref{sec:Sources}, and finally diffuse emission to the GDE (section~\ref{sec:GDE}), FB (section~\ref{sec:Fermi_Bubbles}) and Instrumental CR background (instrumental bkg; section~\ref{sec:observation_setup}). For the fitted models, Central Source and Diffuse emission and Instrumental CR background refer to the same as for the mock dataset. The DM model refers to the rings-fit as explained in section~\ref{sec:analysis_rings}, where the spectral model assumed corresponds to $\langle \sigma v \rangle_\mathrm{th} = 2.2 \times 10^{-26} \, \mathrm{cm^{3}  \,  s^{-1}}$ and the $ZZ$ annihilation channel (see appendix~\ref{ap:consistency_HESS}), with the specific $m_\mathrm{DM}$ assumed described on the table. For the A2 case, we allow a different normalization and index of the GDE background emission inside the region of the central source, as the residuals of the fit are reduced significantly with this choice.}
\label{tab:caseA_spatial_new}
\end{center}
\end{table}

\begin{figure}[t!] 
  \centering 
    \includegraphics[width=0.49\textwidth]{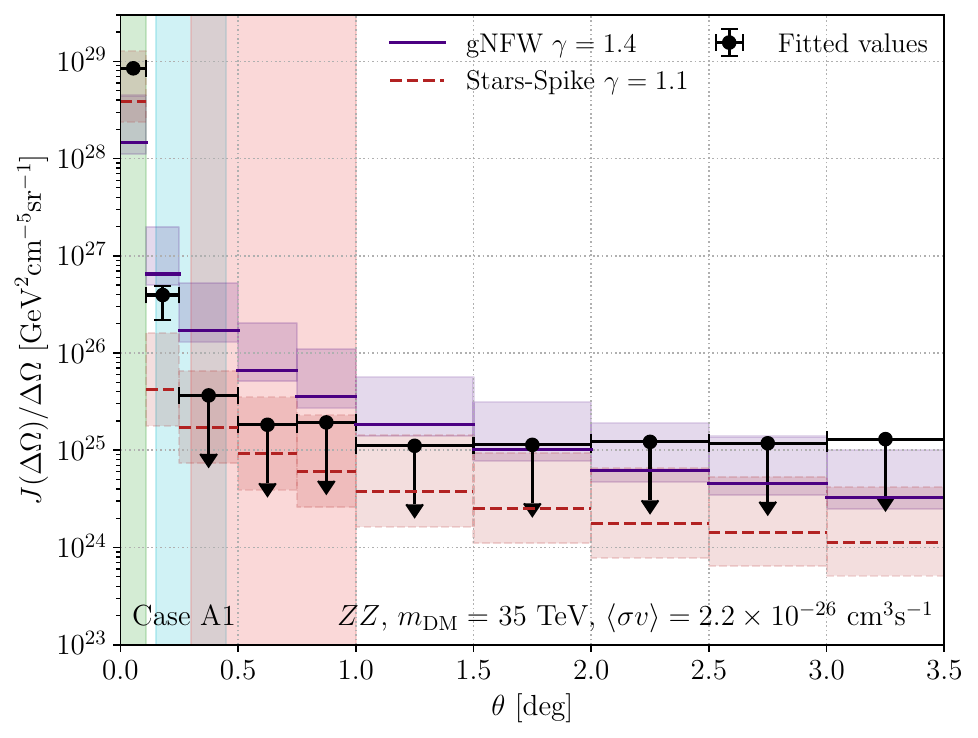}
    \includegraphics[width=0.49\textwidth]{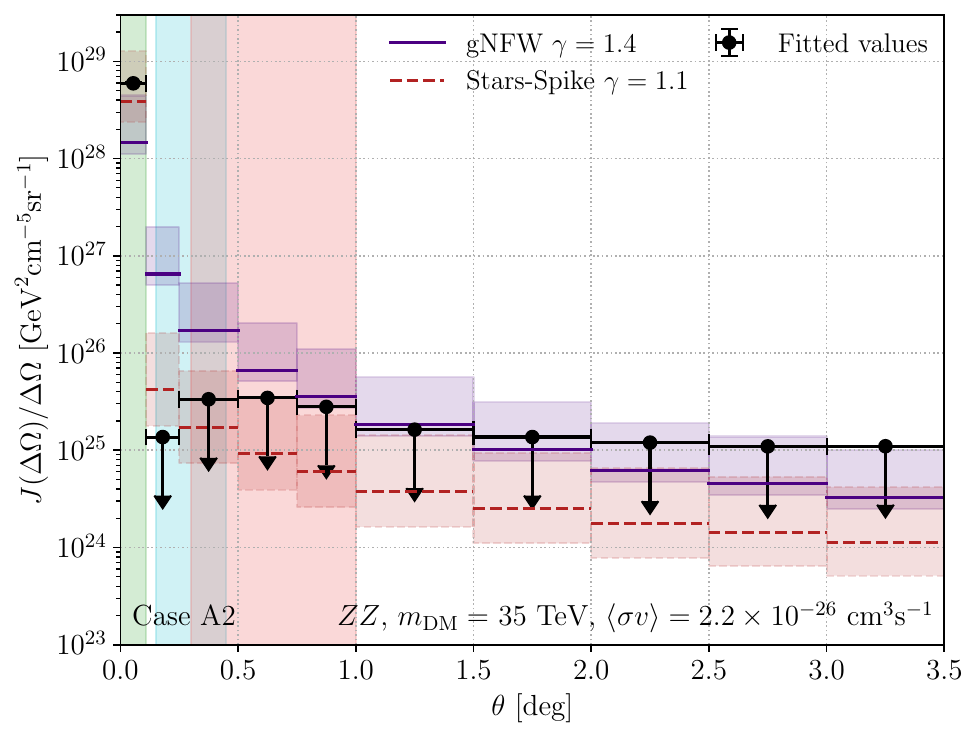}
    \caption{Projected $95 \%$ CL constraints (black markers) to the J-factor per steradian (weighted by the solid angle $\Delta \Omega$ of the corresponding circular region) for Case A (HESS~J1745-290 assumed to have a DM origin) in each ring defined in figure~\ref{fig:rings_representation}. The left panel shows the results for case A1 and the right panel is for case A2 ($m_\mathrm{DM} = 35 \, \mathrm{TeV}$), indeed, the only difference is in the normalization of GDE in the central circle, assuming the $ZZ$ channel and with $\langle \sigma v \rangle_{\mathrm{th}}$. We recall that for bins with $\mathrm{TS} \geq 25$, we show the $2\sigma$ error bars, while for lower-significance bins we report the $95\%$ confidence-level upper limit. The purple lines correspond to the gNFW profile $\gamma = 1.4$ and the dashed red lines to the Stars-Spike with $\gamma = 1.1$, where the colored bands represent the uncertainty of the profiles estimated by Galactic rotation curves \cite{2021PDU....3200826B, 2017MNRAS.465...76M}. For more information, see the text and table~\ref{tab:caseA_spatial_new}. For a comparison, we also show with the vertical bands the regions analyzed in our previous work~\cite{2023JCAP...11..063Z}.}
\label{fig:Rings_NonDM_signal} 
\end{figure}

In figure~\ref{fig:Rings_NonDM_signal}, we show in black the expected fitted values and upper limits on the J-factor per steradian in each circular region (left panel A1, right panel A2). In both cases, the gamma-ray counts created by the source HESS~J1745-290 in the first bins are absorbed by the DM templates and, in the outer bins, only upper limits can be estimated. In the A1 case (left panel of figure~\ref{fig:Rings_NonDM_signal}), if the source HESS~J1745-290 is a signal of a DM spike, we find the signal is consistent with a Stars-Spike profile with $\gamma = 1.1$ (red dashed line), as the recovered J-factor is approximately a factor of two higher than the predicted by the profile, but within the estimated uncertainty. Note that Stars-Spike or gNFW profiles with smaller $\gamma$ are also allowed by the observations, as they would not overshoot the estimated values and upper limits. But, for these cases, the peaks of these profiles could not explain the fitted J-factor. This corresponds to an intermediate possibility, leaving more space for an astrophysical interpretation of the HESS~J1745-290 source. Without assuming a DM spike, the profile that can explain the fitted value in the first circle could correspond to a gNFW with $\gamma = 1.4$ (purple solid line). However, for this profile, most of the outer rings rule it out. It is important to stress that the second angular bin is strongly affected by the leakage of counts from the central source and the modeling of its angular dimension (here a disk of $0.11^\circ$, compatible with HESS data), therefore showing a higher fitted value than expected. At the same time, this leakage has likely created a strong degeneracy between the first and second bins, making inferences from the second bin hard to understand. We note that the background parameters of the astrophysical emission models are recovered within the uncertainties given by the fit.

In the right panel of figure~\ref{fig:Rings_NonDM_signal}, we show the constraints for Case A2. In this case, we consider the possibility of having a mismodeling in the astrophysical background in the inner $\theta < 0.11^\circ$. We represent this mismodeling by an independent fit of the GDE component in the region. In this way, we obtain a new fitted normalization of $\sim 4.8$ and a change in the spectral index of $\sim 0.23$. Interestingly, consistent with our previous work~\cite{2023JCAP...11..063Z}\footnote{We note that, although the best-fit J-factor value for HESS~J1745-290 is similar to that obtained in our previous work~\cite{2023JCAP...11..063Z}, the constraints derived here are less stringent for the Stars-Spike profile. This difference arises from our improved J-factor integration procedure, which allows us to determine the excluded DM density profiles more accurately.} and appendix~\ref{ap:HESS_J1745-290_fit}, the recovered signal in this region is coincident with a profile whose J-factor is $J(\Delta \Omega) \simeq 6.9 \times 10^{23} \, \mathrm{GeV^2 cm^{-5}}$. The second angular bin rules out the gNFW profiles with $\gamma \gtrsim 1.1$, although it might also be affected by the same leakage problem as the A1 case. The outer rings, similar to the A1 case, rule out gNFW profiles with $\gamma \gtrsim 1.2-1.4$. As for the remaining parameters of the astrophysical templates, all are recovered as in the A1 case. Finally, we note that a dedicated study analyzing the possible correlations between the inner rings is needed to draw further conclusions. Given the assumption of a DM origin of HESS~J1745-290, the inner spatial bins are recovered with a very high TS (reaching $\mathrm{TS}>10^3$ in both cases). Finally, in appendix~\ref{ap:consistency_HESS} we show that the mock data simulated in the A1 and A2 cases are consistent with the current H.E.S.S. observations of the GC.

\section{Conclusions}
\label{sec:conclusions}

The GC is known for being a highly active region with an intricate diffuse gamma-ray emission, but, despite the high astrophysical contribution to the signal, it is the nearest DM-rich source to Earth, and is where the strongest DM signal is expected. In this paper, based on the GC CTA Consortium paper~\cite{Acharyya_2021} and our previous work~\cite{2023JCAP...11..063Z}, we have studied the capability of the CTAO to constrain spectrally and spatially a potential gamma-ray DM signal from the inner GC region. To this end, we make use of state-of-the-art gamma-ray emission templates to model the GC's overall emission, including the GDE, FB, and potentially DM-induced signals. 

Following the standard approach used in indirect DM searches, we base the first part of the analysis on assuming different DM density profiles, therefore defining the spatial emission given by figure~\ref{fig:Jfactor_maps}, to investigate the sensitivity of the CTAO to the overall normalization of the flux: the annihilation cross-section $\langle \sigma v \rangle$ (figures~\ref{fig:Z_UL_sigmav} and \ref{fig:tau_b_UL_sigmav}). We update the sensitivity reach of the CTAO for a gamma-ray DM signal in the GC following an approach similar to that in the Consortium paper~\cite{Acharyya_2021}, also mainly based on template-fitting analysis. The main updates consist of: new IRFs (more realistic), new profile (Stars-Spike), new channel ($ZZ$) motivated by our previous work~\cite{2023JCAP...11..063Z}, more precise location of the center of the DM density profile in the Sgr~A* position (instead of the assumed galactic coordinates $l = 0^\circ$, $b=0^\circ$), and an in-depth study of the impact on the results of the treatment of HESS~J1745-290 in the analysis. The inclusion of the treatment of systematic uncertainties, as presented in the GC CTA Consortium paper~\cite{Acharyya_2021}, is beyond the scope of this study and left for future work. Under the adopted emission models and neglecting additional systematic uncertainties, the projected statistical sensitivity reaches the thermal relic cross-section from $m_\mathrm{DM} \sim 100$ GeV to 40 TeV (depending on the profile and channel). We also show that applying a constant mask on HESS~J1745-290 can affect the constraints up to $\mathcal{O}(10)$ for spiked profiles, worsening those from using a template-fitting approach, although it allows us to remain more conservative and agnostic on the models assumed. A further analysis on the impact of the treatment of the masking of HESS~J1745-290 for our results is also presented in appendix~\ref{ap:energy_dependent_mask_UL}. In this Appendix, we show that the projected upper limits are not sensitive to the inclusion of the central source in the fitted models if a constant radius of $0.3^\circ$ is used, given that with this radius the counts leakage is minimized. However, a mask of this kind also eliminates most of the expected  DM  contribution to the signal of the region. On the other hand, when using a smaller energy-dependent mask —based on the PSF of the CTAO—, the leakage of the counts from the central source is not completely contained, making the results dependent on the modeling of the source.

\begin{figure}[t!] 
  \centering 
    \includegraphics[width=0.6\textwidth]{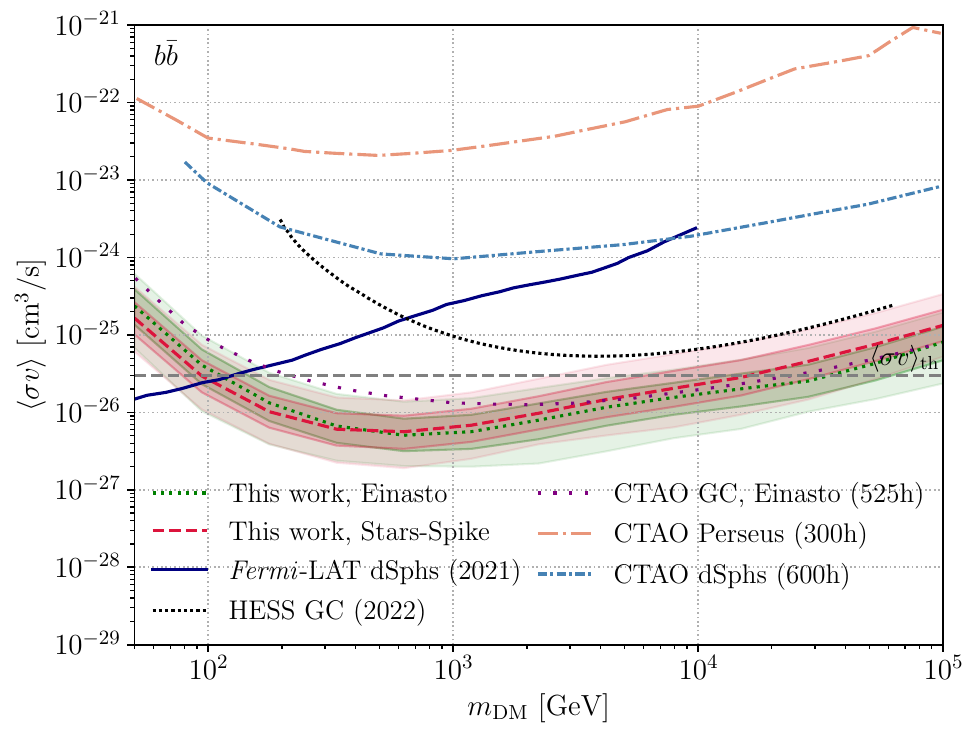}
    \caption{Projected upper limits on the annihilation cross-section $\langle \sigma v \rangle$ with the central source HESS J1745-290 masked in the analyses. We show our constraints for Einasto (dotted green) and Stars-Spike (red dashed) compared with the best constraints available in the literature (\textit{Fermi}-LAT dSphs \cite{2024PhRvD.109f3024M} (solid blue line), H.E.S.S. GC \cite{PhysRevLett.129.111101} (dotted black line)) and the rest of the CTA Consortium papers dedicated to DM sensitivity studies (the GC~\cite{Acharyya_2021} (dotted purple line), Perseus~\cite{CTAConsortium:2023yak} (dash-dotted orange line) and dSphs~\cite{2025MNRAS.tmp.1704A} (dash-dotted blue line)). For our constraints, we also show the $1\sigma$ and $2\sigma$ statistical uncertainties (see appendix~\ref{ap:poissonian_uncertainties}). As a final comparison, we show with the horizontal dashed grey line the thermal relic cross-section.}
\label{fig:UL_comparison_CTAO} 
\end{figure}

To put our projected limits in context, in figure~\ref{fig:UL_comparison_CTAO}, we compare them (with the constant mask for consistency) to the best upper limits available in the literature for the $b\bar{b}$ channel. In the low-mass range ($m_\mathrm{DM} \lesssim 100$ GeV), \textit{Fermi}-LAT dSphs limits \cite{McDaniel:2023bju} (solid blue line) dominate the constraints ruling out the thermal relic up to $m_\mathrm{DM} \sim 200$ GeV, whereas H.E.S.S. GC upper limits \cite{PhysRevLett.129.111101} (dotted light black line) show competitive constraints only a factor of a few above the thermal relic. As shown, our projected constraints for CTAO (dotted green Einasto and dashed red Stars-Spike) are expected to improve H.E.S.S. upper limits by more than 1 order of magnitude at $m_\mathrm{DM} \lesssim 1$ TeV, slowly decreasing to a factor of a few up to $m_\mathrm{DM} \sim 100$ TeV, the highest DM masses considered in this work. Due to the similarity with the Einasto constraints, we do not show the corresponding limits for the NFW, but we note that they are a factor of a few worse than the Einasto limits, mainly due to the differences in DM density profiles, as the NFW is cuspier and more concentrated in the GC than the Einasto. For the same reason, the Stars-Spike profile provides the best constraints, reaching the minimum at $m_\mathrm{DM} \sim 600 \, \mathrm{GeV}$.

In the same figure~\ref{fig:UL_comparison_CTAO}, we also compare our projected constraints with other CTA Consortium papers dedicated to DM sensitivity studies. Starting from top to bottom, the CTAO Perseus' projected constraints\footnote{Totaling up to 600 h of observation time, we take as a benchmark the Burkert-MED modeling presented in \cite{CTAConsortium:2023yak}.} \cite{CTAConsortium:2023yak} (dash-dotted orange line) are the least constraining, mainly because the galaxy cluster is the furthest object of them all. DSphs\footnote{We show the projected constraints computed for the eight candidates presented in \cite{2025MNRAS.tmp.1704A}, modeled with an Einasto profile and with a total of 600h of observation time.}~\cite{2025MNRAS.tmp.1704A} (dash-dotted blue line) provide competitive and solid projected limits, given that these objects present a negligible intrinsic astrophysical flux, therefore making the constraints more independent of the astrophysical flux modeling, and with sound statistics as eight targets are included in the dSphs survey \cite{2025MNRAS.tmp.1704A}. Finally, the GC, being the closest DM-dominated source to Earth, provides the strongest constraints of all, crossing the thermal relic $\langle \sigma v \rangle_\mathrm{th}$ from $m_\mathrm{DM} \sim 200$ GeV to 20 TeV. Comparing the Einasto constraints (dotted green line), our limits are slightly more constraining at lower masses than the CTA Consortium paper (dotted purple line), but for $m_\mathrm{DM} > 3 \, \mathrm{TeV}$, both lines are consistent within the $2\sigma$ uncertainty bands. Note that we show the results with the central source HESS~J1745-290 masked in the analysis, as in the CTA Consortium paper~\cite{Acharyya_2021}. Note that these profiles are centered at the position of Sgr~A* instead of the GC coordinates $l = 0^\circ, \, b=0^\circ$, as assumed in the CTA Consortium paper.

\vspace{\baselineskip}

Furthermore, in this work, we propose to test the CTAO sensitivity to recover spatial information on the DM distribution thanks to its superb FoV and angular resolution. By assuming a value of the annihilation cross-section (the thermal relic), in section~\ref{sec:spatial_sens_rings} we show this analysis under different cases. The idea is to fit the signal normalization as a function of the J-factor across concentric rings, to compare it with different parametrizations of the Galactic DM density profile. This analysis approach is of particular interest to the community, as the expected constraints presented in this work can also be used to rule out DM profiles that are still compatible at the rotation-curve level.

Figure~\ref{fig:Rings_NonDM_signal} (case A) shows that the Stars-Spike profile (with $\gamma = 1.1$) is consistent with the interpretation of the HESS~J1745-290 source as a DM spike made of a 35 TeV thermal WIMP candidate. More flattened profiles are also allowed, corresponding to an intermediate possibility, in which the HESS~J1745-290 emission is only partly created by DM. We find that the gNFW $\gamma = 1.4$ profile can also match the required J-factor for the inner circle, but is ruled out by the outer rings. We have also checked that, when including a DM signal in the mock dataset, similar results are found, as the projected upper limits on the J-factor follow closely the injected NFW DM profile, assessing the validity of our analysis. On the other hand, assuming an astrophysical origin of the central source HESS~J1745-290, case B (appendix~\ref{ap:case_B}, figure~\ref{fig:Rings_NonDM_signal_A}) illustrates that the CTAO is expected to rule out cuspier profiles than gNFW $\gamma \gtrsim 1$ for the GC and $m_\mathrm{DM}\sim 1 \, \mathrm{TeV}$, although the specific value depends on the DM mass.

\begin{figure}[t!] 
  \centering 
    \includegraphics[width=0.99\textwidth]{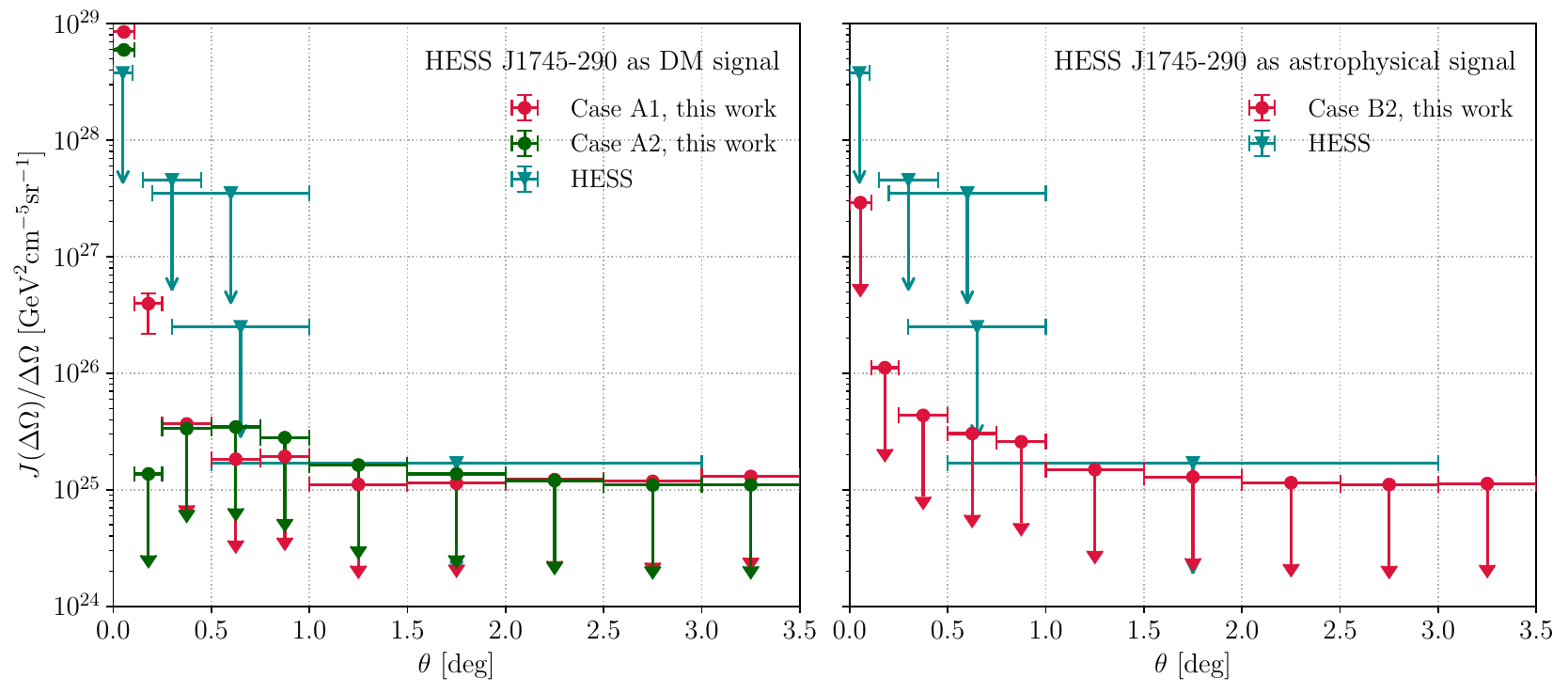}
    \caption{Projected constraints on the J-factor angular distribution following the case A1 (left panel, red markers), A2 (right panel, green markers) and B2 (left panel, red markers), compared with the H.E.S.S. constraints presented in \cite{2023JCAP...11..063Z} (H.E.S.S., light blue markers). For more information, see section~\ref{sec:spatial_sens_rings}. Note that in \cite{2023JCAP...11..063Z}, a DM mass $m_\mathrm{DM} = 35$ TeV and the $ZZ$ channel is assumed, as for the cases shown.}
\label{fig:Jfact_constraints_vs_HESS} 
\end{figure}

To illustrate the sensitivity improvement thanks to CTAO, in figure~\ref{fig:Jfact_constraints_vs_HESS} we compare our projected constraints on the angular distribution of the J-factor with the H.E.S.S. constraints (light blue markers), presented in our previous work~\cite{2023JCAP...11..063Z}, for the case where the HESS~J1745-290 source is considered as a DM signal (Case A, left panel: A1 with red markers and A2 with green markers) and the case in which the central source is treated as astrophysical source (right panel: case B2 with red markers). We choose these three cases to match the assumptions on the DM mass $m_\mathrm{DM} = 35$ TeV and $ZZ$ annihilation channel as in~\cite{2023JCAP...11..063Z}. In all the cases considered, the next data from the CTAO are expected to improve the constraints on previous results by several orders of magnitude in several of the spatial bins. For case B2, assuming HESS~J1745-290 is an astrophysical source, the CTAO will significantly tighten the constraints, nearly in all considered radii, improving even the constraints in the outer parts of the GC. Regarding the emission of the central source HESS~J1745-290, cases A1 and A2 most closely matches the assumptions adopted in ref.~\cite{2023JCAP...11..063Z}. Note that in all of them, it is assumed that HESS~J1745-290 emission corresponds entirely to a DM signal, while the differences are only in the treatment of the background emission inside the inner $0.11^\circ$. Therefore, the first angular bins are consistent with each other, while at $0.25^\circ >\theta > 1^\circ$, our projected constraints improve significantly, similar to case B2. Regarding the possible leakage of counts appearing in the second ring for the cases A1 and A2, we leave a dedicated analysis for future work, with a more complete treatment of systematic uncertainties.

\vspace{\baselineskip}

This work shows the potential of the CTAO for DM analyses in the GC. Thanks to the capabilities of the CTAO, under the presented analysis the projected upper limits on the annihilation cross-section are expected to be very competitive compared with the rest of the literature. Furthermore, the CTAO is expected to recover information and even notably constrain the DM density profile. This shows another way of probing DM in the GC, as two independent measurements can be compared, without the need to assume any spatial distribution. Because DM searches in the GC are of particular interest to the community, this type of analysis may also be valuable for next-generation telescopes. The upcoming SWGO observatory is projected to have its best flux sensitivity at $\sim 35 \, \mathrm{TeV}$ (improving any other gamma-ray telescope at those energies) with a competitive angular resolution \cite{2025arXiv250601786S}, further motivating a study on the central source HESS~J1745-290.

\acknowledgments

The authors thank Manuela Vecchi, Vitor de Souza, Emmanuel Moulin and all members of the DAMASCO group\footnote{\href{https://projects.ift.uam-csic.es/damasco/}{https://projects.ift.uam-csic.es/damasco/}} for fruitful discussions. JZP's contribution to this work has been supported by the \textit{FPI Severo Ochoa} PRE2021-099137 grant and the PID2022-139841NB-I00, PID2024-155874NB-C21. This publication has also been funded within the framework of the R\&D\&I Project CEX2025-001574-S and CEX2020-001007-S, funded by MCIN/AEI\slash10.13039\slash501100011033. The research presented in this publication falls within the research line 'Origin and Composition of the Universe: Astroparticles and Cosmology (Astro/Cosmo)'. The work of CE is supported by the European Union through the grant ``UNDARK'' of the Widening participation and spreading excellence programme (project number 101159929). JZP also thanks the MULTIDARK Project RED2022-134411-T. The simulations and numerical computations made in this paper have been performed on the Hydra HPC cluster at the Instituto de Física Teórica (Universidad Autónoma de Madrid IFT UAM-CSIC) and the HPC system Vega at the Institute of Information Science, funded by the HPC RIVR consortium and EuroHPC JU. This work is partially funded by the European Commission – NextGenerationEU, through Momentum CSIC Programme: Develop Your Digital Talent. We acknowledge HPC support by Emilio Ambite, staff hired under the Generation D initiative, promoted by Red.es, an organisation attached to the Spanish Ministry for Digital Transformation and the Civil Service, for the attraction and retention of talent through grants and training contracts, financed by the Recovery, Transformation and Resilience Plan through the EU’s Next Generation funds. JPR's and CE's contributions are co-funded by the European Union’s Horizon Europe research and innovation program under the Marie Sklodowska-Curie COFUND Postdoctoral Programme grant agreement No.101081355-SMASH and from the Republic of Slovenia and the European Union from the European Regional Development Fund. Views and opinions expressed are however those of the authors only and do not necessarily reflect those of the European Union or European Research Executive Agency. Neither the European Union nor the granting authority can be held responsible for them. JPR's contribution is also funded by the Conselleria de Educación, Universidades y Empleo Research Project "Towards a foundation model for astrophysical source detection across wavelengths: a machine-learning/AI approach to analyse the gamma-ray sky (GAMMA)”, project CIDEIG/2026/25.

\appendix

\section{Discussion on HESS~J1745-290}
\label{ap:HESS_J1745-290_fit}

\begin{table}[t!]
\begin{center}
\begin{tabular}{|c|c|c|c|c|c|c|}
\hline
                                                                               & \textbf{Parameter}  & \textbf{Value}          & \textbf{Error}        & \textbf{Unit}                      & \textbf{$\chi^2$}      & \textbf{$\chi^2$/dof} \\ \hline
\multirow{3}{*}{\textbf{PLEC}}                                                 & $\Phi_0$            & $2.543 \times 10^{-15}$ & $8.2 \times 10^{-17}$ & $\mathrm{GeV^{-1} cm^{-2} s^{-1}}$ & \multirow{3}{*}{23.39} & \multirow{3}{*}{1.11}  \\ \cline{2-5}
                                                                               & $\Gamma$            & $2.149$                 & $0.029$               &                                    &                        &                        \\ \cline{2-5}
                                                                               & $E_\mathrm{cutoff}$ & $10700$                 & $2100$                & GeV                                &                        &                        \\ \hline
\multirow{4}{*}{\textbf{\begin{tabular}[c]{@{}c@{}}DM + \\ PLEC\end{tabular}}} & $J(\Delta \Omega)$            & $4.5 \times 10^{23}$   & $1.2 \times 10^{23}$  & $\mathrm{GeV^{2} cm^{-5}}$         & \multirow{4}{*}{17.49} & \multirow{4}{*}{0.87}  \\ \cline{2-5}
                                                                               & $\Phi_0$            & $1.06 \times 10^{-15}$  & $3.1 \times 10^{-16}$ & $\mathrm{GeV^{-1} cm^{-2} s^{-1}}$ &                        &                        \\ \cline{2-5}
                                                                               & $\Gamma$            & $2.56$                  & $0.15$                &                                    &                        &                        \\ \cline{2-5}
                                                                               & $E_\mathrm{cutoff}$ & $6 \times 10^{11}$      & $4 \times 10^{15}$    & GeV                                &                        &                        \\ \hline
\multirow{3}{*}{\makecell{\textbf{DM +} \\ \textbf{PL}}}                                              & $J(\Delta \Omega)$            & $4.5 \times 10^{23}$   & $1.2 \times 10^{23}$  & $\mathrm{GeV^{2} cm^{-5}}$         & \multirow{3}{*}{17.49} & \multirow{3}{*}{0.83}  \\ \cline{2-5}
                                                                               & $\Phi_0$            & $1.06 \times 10^{-15}$  & $3.1 \times 10^{-16}$ & $\mathrm{GeV^{-1} cm^{-2} s^{-1}}$ &                        &                        \\ \cline{2-5}
                                                                               & $\Gamma$            & $2.55$                  & $0.15$                &                                    &                        &                        \\ \hline
\end{tabular}
\caption{Best-fit model parameters for the HESS~J1745-290 observed emission in the GC. Three models are compared: a pure astrophysical model (PLEC, eq.~\ref{eq:flux_PowerLaw_ExpCutoff}), a combination of DM+PLEC, and a combination of DM+PL. We list the value, error and unit of the fitted parameters. Also, we show the best $\chi^2$ value. Following \cite{2023JCAP...11..063Z}, the DM model corresponds to the $ZZ$ channel and $m_\mathrm{DM} = 35$ TeV.}
\label{tab:HESS_J1745-290_bestfit}
\end{center}
\end{table}

\begin{figure}[t!] 
  \centering 
    \includegraphics[width=0.99\textwidth]{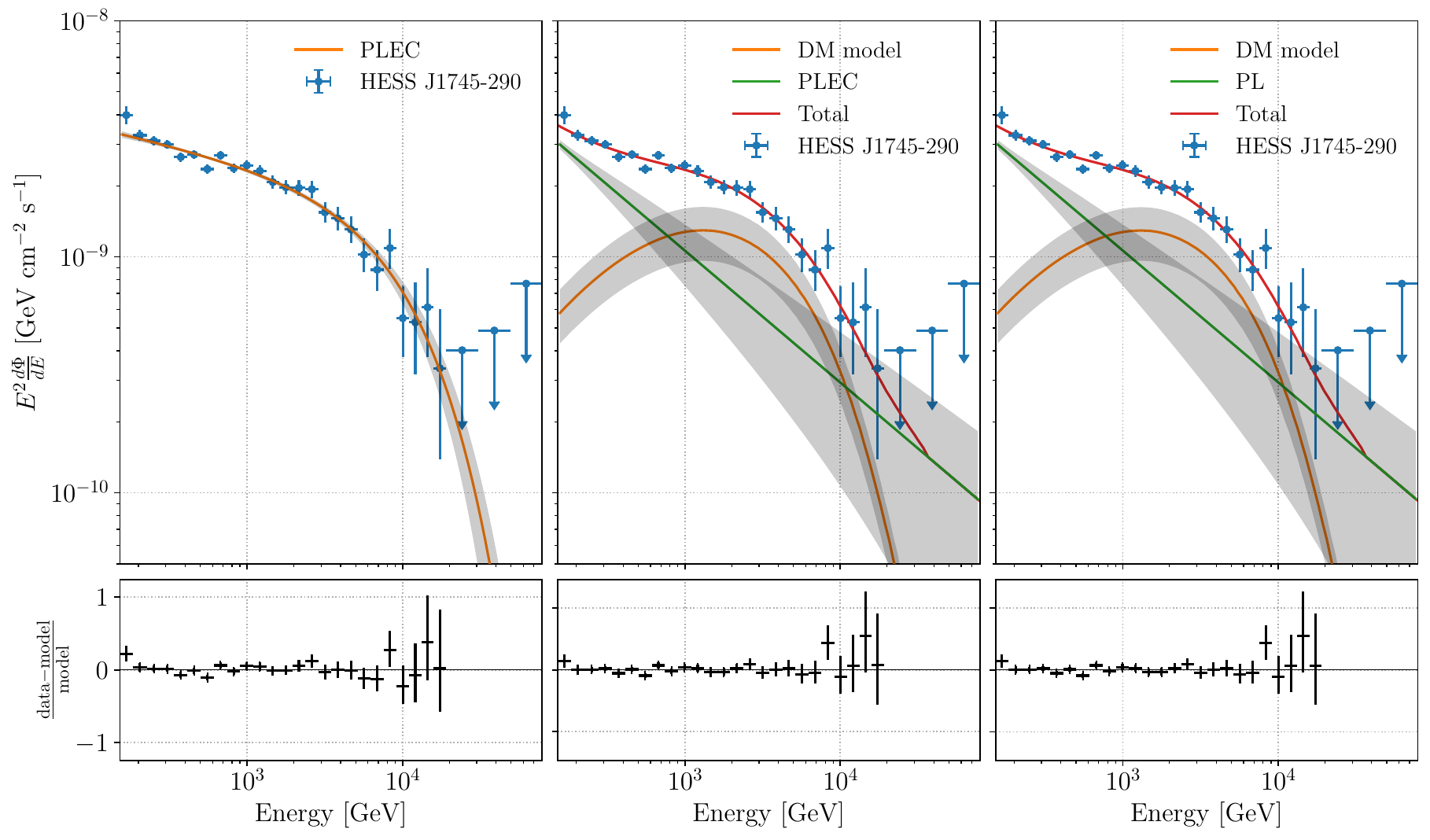}
    \caption{Best-fit (first row) and residuals (second row) to the central source HESS~J1745-290. We show the best fit to the astrophysical model (left column, eq.~\ref{eq:flux_PowerLaw_ExpCutoff}), a combination of DM flux and a PLEC background (second column, eq.~\ref{eq:flux_DM}) and a combination of DM flux and a PL background (third column). Following \cite{2023JCAP...11..063Z}, the DM model corresponds to the $ZZ$ channel and $m_\mathrm{DM} = 35$ TeV.}
\label{fig:HESS_J1745-290_bestfit} 
\end{figure}

Throughout this work, we have considered whether the emission from HESS~J1745-290 could have a DM origin or, on the contrary, if it is purely astrophysical. In this Appendix, we repeat part of the analysis presented in ref.~\cite{2023JCAP...11..063Z}, to quantify statistically which components are preferred by the data. We do so by computing the TS of the fit to the observed H.E.S.S. flux with respect to a purely astrophysical source (given by a power law with exponential cutoff (PLEC) (eq.~\ref{eq:flux_PowerLaw_ExpCutoff})), and the combined scenario of DM and PLEC. Following \cite{2023JCAP...11..063Z}, we fixed the DM mass $m_\mathrm{DM} = 35$ TeV and the $ZZ$ annihilation channel to ensure the best fit, and we leave free the J-factor parameter, assuming the thermal relic cross-section $\langle \sigma v \rangle_\mathrm{th} = 2.2 \times 10 ^{-26}  \,  \mathrm{cm^{3}  \,  s^{-1}}$~\cite{2012PhRvD..86b3506S}. In figure~\ref{fig:HESS_J1745-290_bestfit} we show the fits (first row) and the corresponding residuals (second row) for the astrophysical PLEC case (first column) and the combined DM+PLEC case (second column). In table~\ref{tab:HESS_J1745-290_bestfit} we report the values of the fitted parameters and the best $\chi^2$ value. Given that the DM+PLEC model has a very large estimated value of $E_\mathrm{cutoff}$, in the third column of figure~\ref{fig:HESS_J1745-290_bestfit}, we repeat the same exercise computing the fit to DM and a power law (PL) ($d\Phi/dE = \Phi_0 (E/\mathrm{GeV})^{-\Gamma}$) scenario, yielding very similar results to the DM+PLEC case. Comparing the latter, the data favor models including DM (with PL or PLEC) over the pure PLEC model, even though all cases are consistent with the H.E.S.S. data. Regarding the DM fit, the J-factor recovered corresponds to a boost factor of $\sim 660$ over the NFW profile adopted in this work, consistent with a Stars-Spike profile with $\gamma \sim 1-1.1$.

\section{HESS~J1745-290: Fitted or Masked?}
\label{ap:energy_dependent_mask_UL}

The results presented in figures~\ref{fig:Z_UL_sigmav} and \ref{fig:tau_b_UL_sigmav} illustrate the expected upper limits for the analysis in which we mask HESS~J1745-290 (with a constant mask radius of $0.3^\circ$), or in the case in which we model the source with a power law with an exponential cut-off. The first case corresponds to the most conservative approach, as no assumptions on the HESS~J1745-290 source are required to perform the analysis.

\begin{figure}[t!] 
  \centering 
    \includegraphics[width=0.49\textwidth]{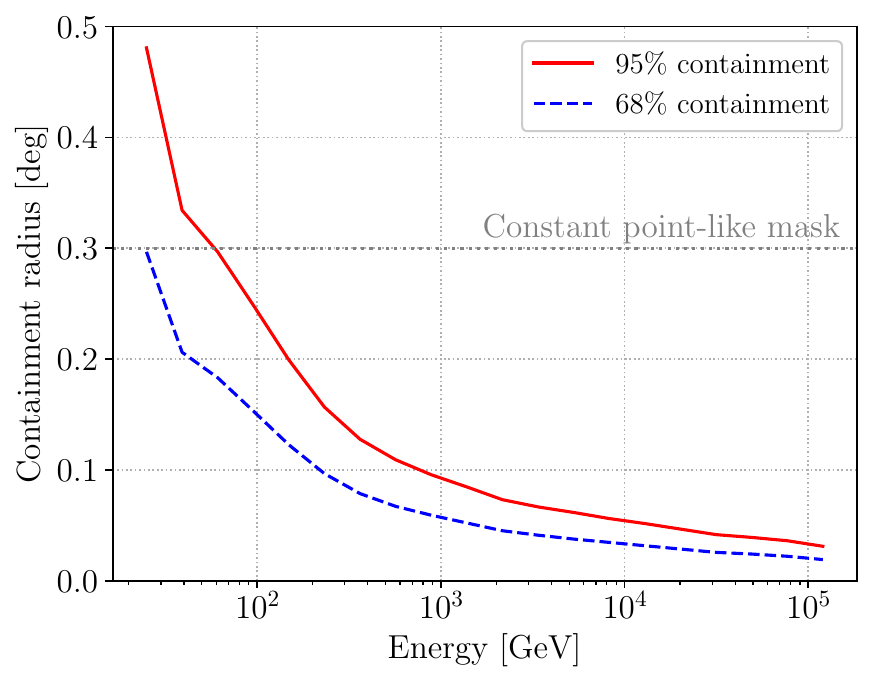}
    \includegraphics[width=0.49\textwidth]{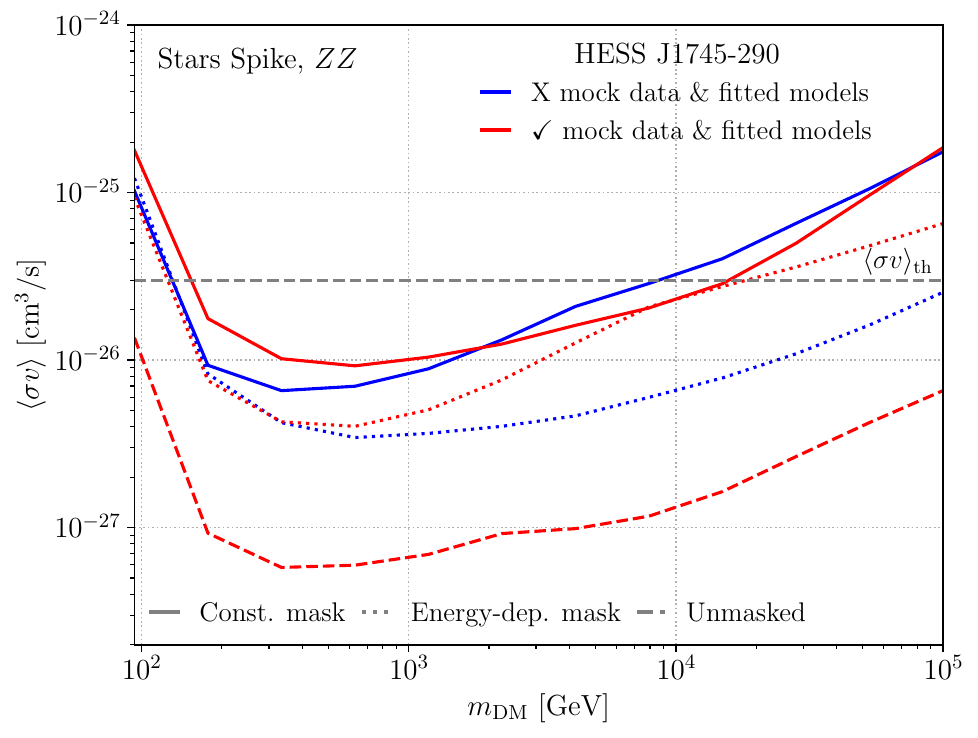}
    \caption{Left panel: angular sensitivity of the CTAO as a function of the energy of the emitted photons, where the solid red line represents the $95\%$ containment radius, which defines the energy-dependent mask of the source HESS~J1745-290; and the dashed blue line represents the $68\%$ containment radius. The horizontal dotted grey line is the constant mask radius adopted for the rest of the point-like sources in the region. Right panel: projected constraints for the $ZZ$ annihilation channel and Stars-Spike profile, comparing different masking schemes and the exclusion (blue lines) and inclusion (red lines) of HESS~J1745-290 in the mock dataset and fitted models. Solid lines correspond to the constant mask, dotted lines to the energy-dependent mask, and the dashed line is for the unmasked case.}
\label{fig:energy_dependent_mask} 
\end{figure}

In this Appendix, we show how the results can vary depending on the assumptions made about the central emission. First, we study whether using a second masking scheme based on the $95\%$ containment radius for a point-like source of the CTAO (figure~\ref{fig:energy_dependent_mask}, left panel), which, except at low energies $\mathrm{E} < 60  \,  \mathrm{GeV}$, is smaller than the constant point-like mask of $0.3^\circ$ adopted. With this approach, we determine whether the adopted masks are sufficiently wide to prevent any leakage in the final results. The DM density profile used for this comparison is the Stars-Spike, as it is the cuspiest profile, and the one for which we expect the most distinct differences. Note that these results depend on the assumed emission model for HESS J1745-290. A dedicated study will therefore be necessary once the first CTAO observations become available.

We study whether using a smaller mask for HESS~J1745-290 allows us to obtain better results while still allowing us to benefit from the agnostic approach. We define this second masking scheme based on the PSF of the CTAO, more specifically, on the $95\%$ containment radius for a point-like source (figure~\ref{fig:energy_dependent_mask}, left panel), which, except at low energies $\mathrm{E} < 60  \,  \mathrm{GeV}$, for most of the energy bins the $95\%$ containment radius is smaller than the constant point-like mask of $0.3^\circ$ adopted. However, a final check is needed to verify whether, with the $95\%$ containment radius, there is no significant leakage of counts that can bias the upper limits or, even, produce a spurious detection. For this step, we compute the upper limits on the annihilation cross-section $\langle \sigma v \rangle$ with and without including the HESS~J1745-290 template in the mock dataset and in the fitted models. With this approach, we determine whether the adopted masks are sufficiently wide to prevent any leakage in the final results. The DM density profile used for this comparison is the Stars-Spike, as it is the cuspiest profile, and the one for which we expect the most distinct differences.

We show in the right panel of figure~\ref{fig:energy_dependent_mask} the projected constraints for the $ZZ$ annihilation channel and Stars-Spike profile, comparing different masking schemes and the exclusion (blue
lines) and inclusion (red lines) of HESS~J1745-290 in the mock dataset and fitted models. Regarding the masking scheme, the solid lines correspond to the constant mask, the dotted lines to the energy-dependent mask, and the dashed line is for the unmasked case. The best expected constraints correspond to the unmasked approach, even reaching two orders of magnitude below the thermal relic at $m_\mathrm{DM} \sim 300$ GeV. This corresponds to the case in which the template can explain the observed signal perfectly, allowing less contribution in the central source from the DM annihilation signal. But this approach might include other sources of uncertainty coming from the mismodeling of the diffuse and central emission. The second most constraining approach corresponds to the energy-dependent mask, with the central source not included in the mock data nor in the fitted models. This constraint at lower masses converges to the constant mask. Whereas, at higher masses, the mask has a much smaller radius, thus improving the constant mask and showing a parallel trend to the constraint of the unmasked analysis. Despite this intuitive behaviour, when including HESS~J1745-290 in the mock dataset and fitted models, the constraints are generally similar in the constant mask case, whereas in the energy-dependent case, they are worse by a factor of a few at higher masses (even though well below the thermal relic), probably related to a leakage of counts due to the different angular size of the masks adopted in the two approaches. 

In conclusion, the results are very dependent on the masking scheme chosen when investigating very cuspy profiles and particularly bright sources located at the peak of the profiles, showing that a spectral and morphological understanding of the astrophysical emission in the region is extremely important. A conservative and safe approach is to always include the masked source in the fitted models, so the leaked counts are safely taken into account in the analysis.

\section{Poissonian Uncertainties}
\label{ap:poissonian_uncertainties}

\begin{figure}[t!] 
  \centering 
    \includegraphics[width=0.49\textwidth]{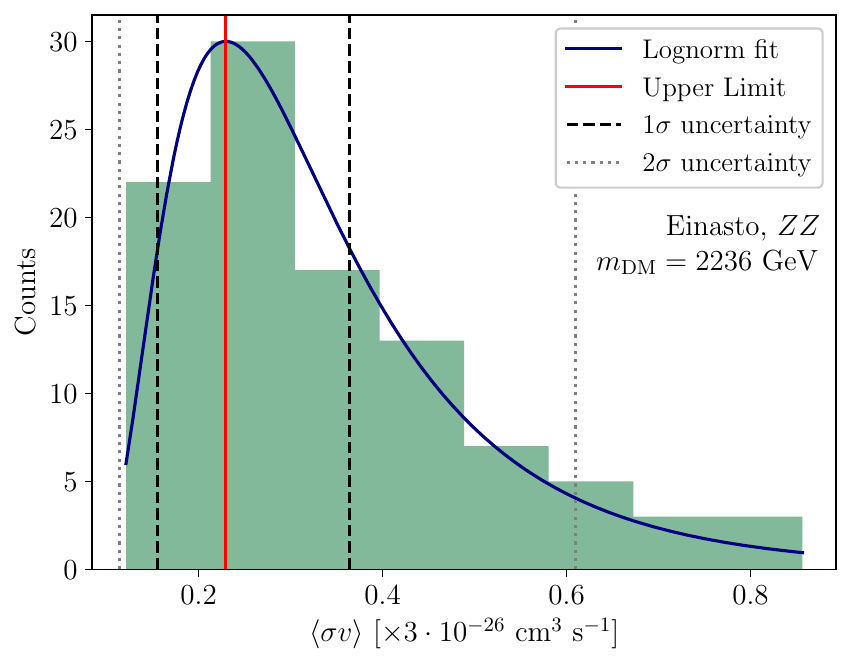}
    \includegraphics[width=0.49\textwidth]{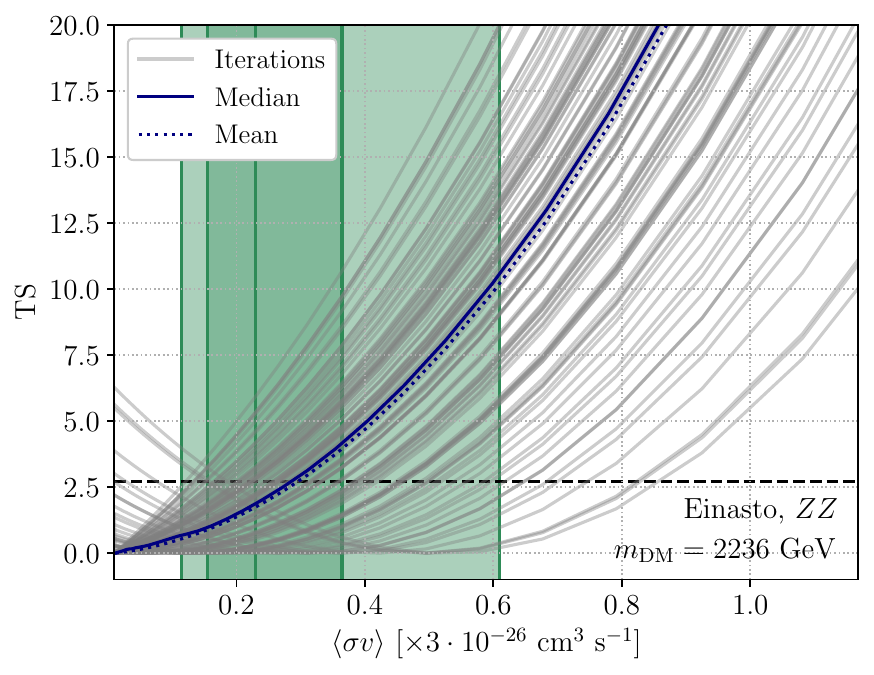}
    \caption{Convergence of the annihilation cross-section $\langle \sigma v \rangle$ projected upper limits of the 100 simulations. This particular case corresponds to a DM mass $m_{\mathrm{DM}} = 2236$ GeV annihilating into the $ZZ$ channel for the Einasto profile with HESS~J1745-290 masked. Left panel: Histogram of the $95\%$ constraint for the annihilation cross-section $\langle \sigma v \rangle$.  In dark blue, we show the log-normal fit of the histogram, and the vertical lines show the final $2\sigma$ upper limit (solid red), the $1\sigma$ (dashed black) and the 2$\sigma$ statistical uncertainties. Right panel: TS profiles (dotted grey) as a function of the annihilation cross-section $\langle \sigma v \rangle$. In blue, we show the median (solid blue line) and mean (dotted line). For consistency, the green vertical lines represent the final upper limit, with its $1\sigma$ and $2\sigma$ uncertainties. One can check that most of the grey curves cross 2.71 (black horizontal dashed line) inside the green bands.}
\label{fig:UL_histogram} 
\end{figure}

To estimate the Poissonian noise of the mock dataset simulations (as explained in section~\ref{sec:Data_Analysis}), one possible method is to create a sample of simulations in which it can be checked whether the estimated parameters converge to a certain value \cite{CTAConsortium:2023yak, 2026arXiv260504890Z}. In our case, for the computation of the projected annihilation cross-section $\langle \sigma v \rangle$ upper limits, we create 100 simulations of each sky realization (i.e., the DM annihilation channel, the DM mass $m_\mathrm{DM}$ and the DM density profile). From the set of 100 simulations, we can directly obtain 100 values of each of the parameters left free in the likelihoods. As a first step, we checked that all the fitted parameters of the background models are consistent with the simulated ones.

Regarding the DM annihilation cross-section $\langle \sigma v \rangle$, we show in the left panel of figure~\ref{fig:UL_histogram}, as an example, the histogram of the 100 $\langle \sigma v \rangle$ projected upper limits (for the particular case of an Einasto profile, the $ZZ$ channel, $m_\mathrm{DM} = 2236$ GeV and HESS~J1745-290 masked). We also fit the values to a log-normal distribution (in blue), from which we can directly estimate the representative $95\%$ upper limit (the peak of the function, solid red line) and the $1\sigma$ (dashed black lines) and $2\sigma$ (dotted grey lines) uncertainty bands.

To have a final check on the convergence of the results, we also verify the consistency of the 100 likelihood curves. For this, in the right panel of figure~\ref{fig:UL_histogram}, we show in grey the set of likelihood curves (for the same case as the left panel) and in green the final upper limit, with its $1\sigma$ and $2\sigma$ uncertainties. As can be seen, most of the grey curves cross 2.71 (black horizontal line) inside the green bands (the $1\sigma$ and $2\sigma$ uncertainties estimated in the left panel). In blue, we also show the median (solid line) and mean (dotted line) of the set of curves.

\section{Mock Data Consistency with H.E.S.S. Observations}
\label{ap:consistency_HESS}

\begin{figure}[t!] 
  \centering 
    \includegraphics[width=0.99\textwidth]{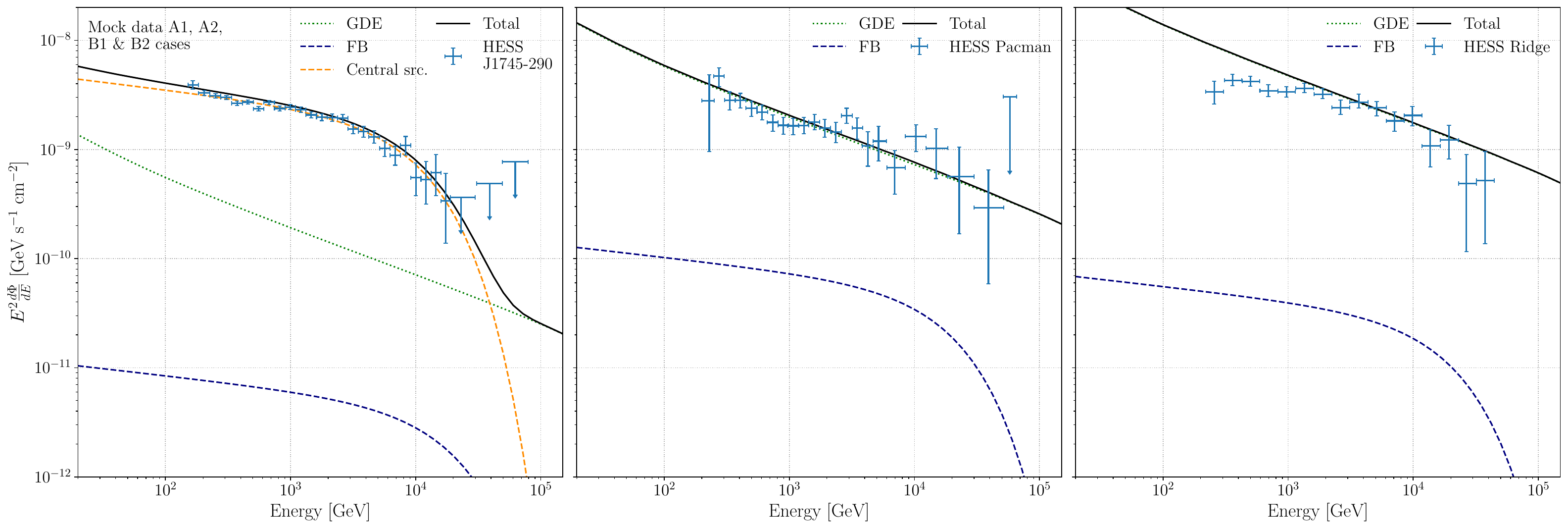}
    \caption{Mock data used in each of the cases presented in section~\ref{sec:spatial_sens_rings}, compared with H.E.S.S. observations of the GC. The H.E.S.S. data shown is HESS~J1745-290 \cite{2009A&A...503..817A, 2016Natur.531..476H} (left panel), Pacman region \cite{2016Natur.531..476H} (central panel) and Ridge \cite{2018A&A...612A...9H} (right panel).}
\label{fig:HESS_comparison_mockdata} 
\end{figure}

This Appendix illustrates the consistency of our simulations presented in section~\ref{sec:spatial_sens_rings} with the current observations of the GC made by H.E.S.S. To do so, we compute the corresponding flux used for the mock datasets integrated in different regions, namely HESS~J1745-290 (corresponding to the central source) \cite{2009A&A...503..817A, 2016Natur.531..476H}, the Pacman region \cite{2016Natur.531..476H} and the Galactic Ridge \cite{2018A&A...612A...9H}. In figure~\ref{fig:HESS_comparison_mockdata} we show the comparison with HESS~J1745-290 (first column), Pacman (second column) and Ridge (third column) and the main cases A1, A2, B1 and B2 (first row)).

\section{Prospective Upper Limits for the $\tau^+\tau^-$ and $b\bar{b}$ Channels}
\label{ap:tau_b_UL}

\begin{figure}[t!] 
  \centering 
    \includegraphics[width=0.49\textwidth]{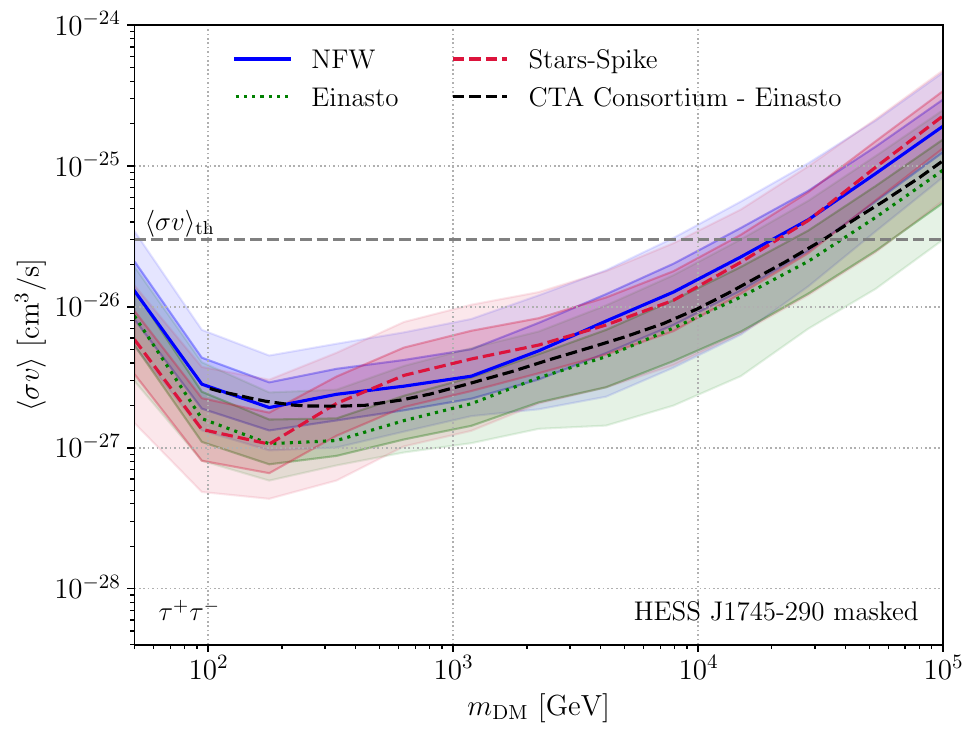}
    \includegraphics[width=0.49\textwidth]{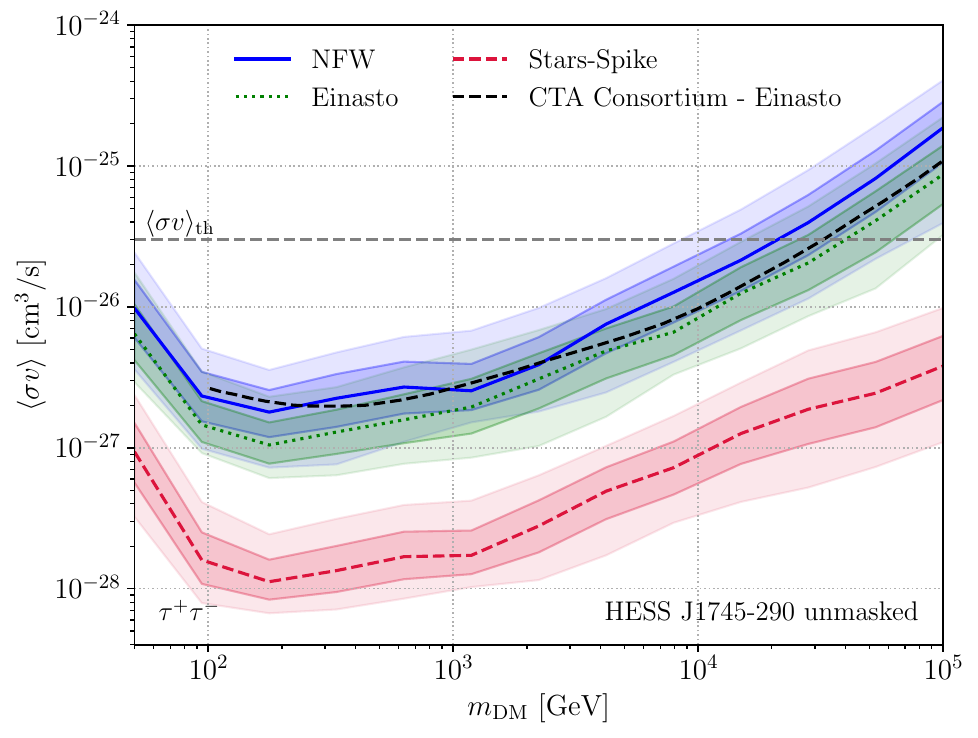}
    \includegraphics[width=0.49\textwidth]{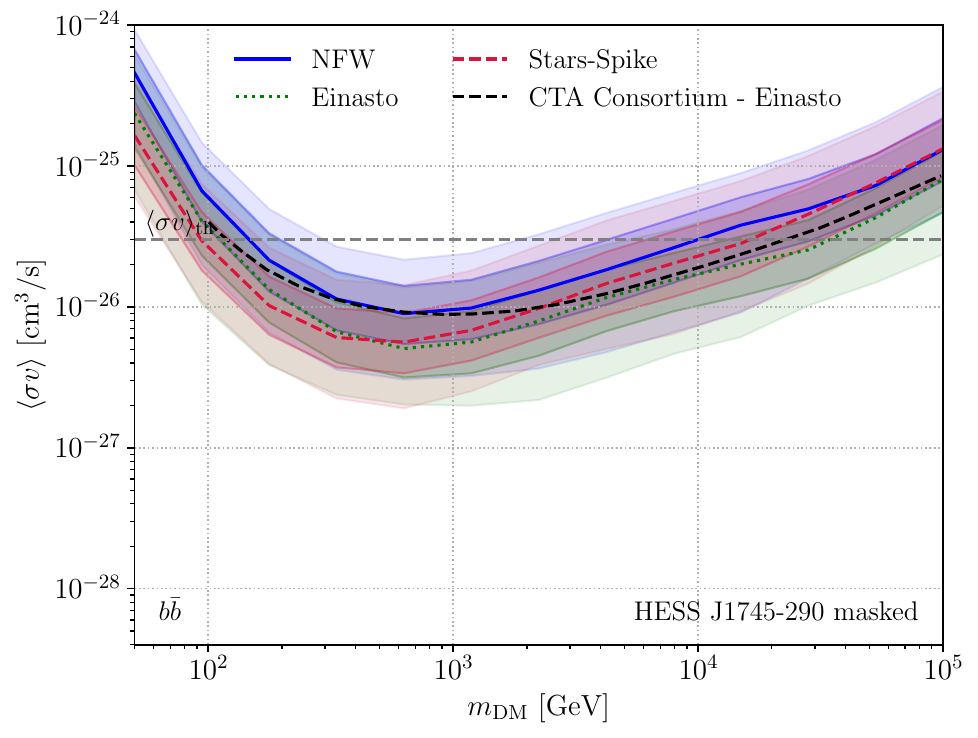}
    \includegraphics[width=0.49\textwidth]{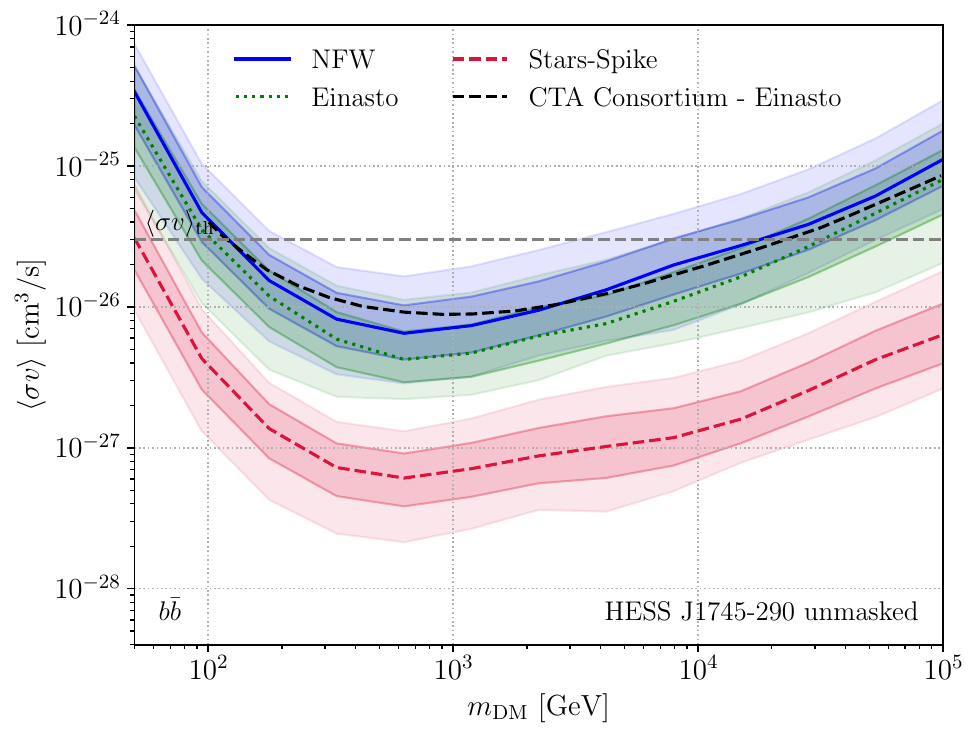}
    \caption{Same as figure~\ref{fig:Z_UL_sigmav}, but for the $\tau^+\tau^-$ (upper row) and $b\bar{b}$ (lower row) channels. The black dot-dashed line represents the previous constraints obtained from the GC CTA Consortium paper~\cite{Acharyya_2021}, corresponding to the Einasto profile.}
\label{fig:tau_b_UL_sigmav} 
\end{figure}

We present in this Appendix the projected upper limits on the $\langle \sigma v \rangle$ parameter for the $\tau^+\tau^-$ and $b\bar{b}$ annihilation channels (figure~\ref{fig:tau_b_UL_sigmav}). As in the case of the $ZZ$ channel (figure~\ref{fig:Z_UL_sigmav}), only in the very cuspy profiles (the Stars-Spike profile, dashed red line), there is an appreciable difference between the masking and unmasking of HESS~J1745-290, completely ruling out the thermal-relic parameter space for this profile. For the NFW (solid blue line) and Einasto (dotted green line), there is a difference by a factor of a few, more noticeable at lower DM masses $m_\mathrm{DM} \sim 200$ GeV. Moreover, we also show the constraints presented in the GC Consortium paper~\cite{Acharyya_2021}, computed with the Einasto profile\footnote{Among the different constraints presented in the GC Consortium paper~\cite{Acharyya_2021}, we restrict the comparison to the benchmark projected upper limit.} (dot-dashed black line) and with the same mask for the source HESS~J1745-290. We can see that our Einasto results are, in general, slightly more constraining in all cases, but compatible within $2 \sigma$ estimated uncertainties.

\section{HESS~J1745-290 as Astrophysical Source: Case B}
\label{ap:case_B}

In Case B, we assume that all emission from the GC is of astrophysical origin. We therefore fit the dataset using all the astrophysical components, including HESS~J1745-290, so the constraints on the J-factor correspond to DM density profiles that the CTAO can rule out, assuming the selected channel and DM mass. We recall that for the DM flux, we assume the thermal relic cross-section and the $ZZ$ annihilation channel, although we verified that changing the annihilation channel yields similar results. In table~\ref{tab:caseB_spatial_new}, we schematically show the models chosen for this analysis.

\begin{table}[t!]
\begin{center}
\begin{tabular}{|cc|c|c|}
\hline
\multicolumn{2}{|c|}{}                                                                                                                                                                                             & \textbf{Case B1}                                                                     & \textbf{B2}                                                                      \\ \hline \hline
\multicolumn{1}{|c|}{\multirow{4}{*}{\textbf{\begin{tabular}[c]{@{}c@{}}Mock\\ data\end{tabular}}}}     & \textbf{DM signal}                                                                                       & Not included                                                                                    & Not included                                                                                     \\ \cline{2-4} 
\multicolumn{1}{|c|}{}                                                                                  & \textbf{Central source}                                                                                  & \begin{tabular}[c]{@{}c@{}}HESS\\ J1745-290\end{tabular}                             & \begin{tabular}[c]{@{}c@{}}HESS\\ J1745-290\end{tabular}                              \\ \cline{2-4} 
\multicolumn{1}{|c|}{}                                                                                  & \multirow{2}{*}{\textbf{\begin{tabular}[c]{@{}c@{}}Diffuse emission\\ \& instrumental bkg\end{tabular}}} & \multirow{2}{*}{Included}                                                        & \multirow{2}{*}{Included}                                                         \\
\multicolumn{1}{|c|}{}                                                                                  &                                                                                                          &                                                                                      &                                                                                       \\ \hline \hline
\multicolumn{1}{|c|}{\multirow{4}{*}{\textbf{\begin{tabular}[c]{@{}c@{}}Fitted\\ models\end{tabular}}}} & \textbf{DM model}                                                                                        & \begin{tabular}[c]{@{}c@{}}Concentric rings\\ $m_\mathrm{DM} = 1$ TeV\end{tabular} & \begin{tabular}[c]{@{}c@{}}Concentric rings\\ $m_\mathrm{DM} = 35$ TeV\end{tabular} \\ \cline{2-4} 
\multicolumn{1}{|c|}{}                                                                                  & \textbf{Central source}                                                                                  & \begin{tabular}[c]{@{}c@{}}HESS\\ J1745-290\end{tabular}                             & \begin{tabular}[c]{@{}c@{}}HESS\\ J1745-290\end{tabular}                              \\ \cline{2-4} 
\multicolumn{1}{|c|}{}                                                                                  & \multirow{2}{*}{\textbf{\begin{tabular}[c]{@{}c@{}}Diffuse emission\\ \& instrumental bkg\end{tabular}}} & \multirow{2}{*}{Background}                                                          & \multirow{2}{*}{Background}                                                           \\
\multicolumn{1}{|c|}{}                                                                                  &                                                                                                          &                                                                                      &                                                                                       \\ \hline
\end{tabular}
\caption{Same as table~\ref{tab:caseA_spatial_new}, but for the cases B1 and B2. For more information, see the text.}
\label{tab:caseB_spatial_new}
\end{center}
\end{table}

\begin{figure}[t!] 
  \centering 
    \includegraphics[width=0.49\textwidth]{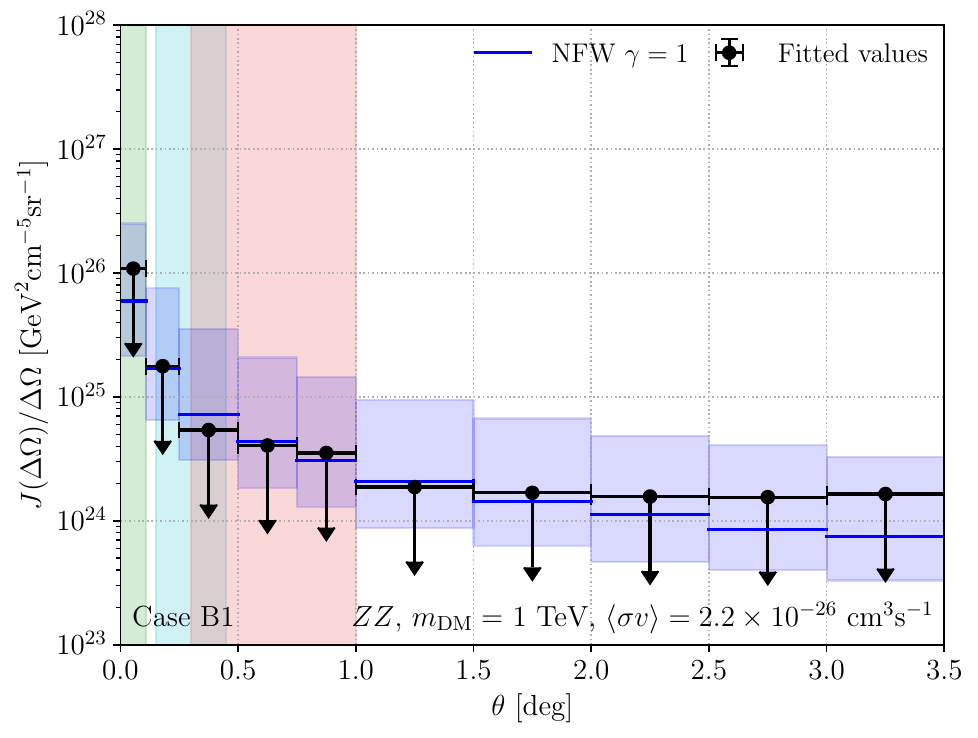}
    \includegraphics[width=0.49\textwidth]{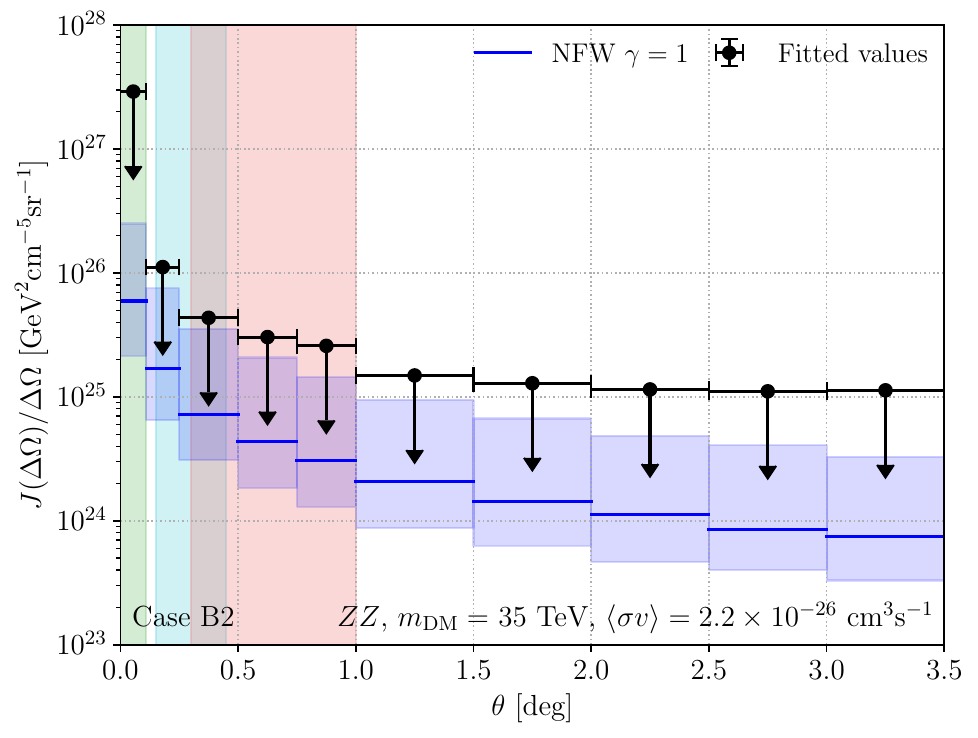}
    \caption{Same as figure~\ref{fig:Rings_NonDM_signal}, but for the B1 ($m_\mathrm{DM} = 1 \, \mathrm{TeV}$) and B2 ($m_\mathrm{DM} = 35 \, \mathrm{TeV}$) cases. The colored blue line corresponds to the integrated J-factors for the NFW ($\gamma = 1$), where the colored bands represent the uncertainty of the profile estimated by Galactic rotation curves \cite{2021PDU....3200826B, 2017MNRAS.465...76M}. For more information, see the text and table~\ref{tab:caseB_spatial_new}.}
\label{fig:Rings_NonDM_signal_A} 
\end{figure}

The projected results obtained with this case are presented in figure~\ref{fig:Rings_NonDM_signal_A}, where we show in black the expected constraints on the J-factor per steradian in each ring. The left panel explores the constraints for a DM mass of 1 TeV (case B1) and the right panel for 35 TeV, our benchmark model (case B2). We do so to sample how the projected constraints vary under the assumption of the DM mass. As the DM differential flux scales as $\propto 1/m_\mathrm{DM}^2$, lowering the mass value increases the differential DM flux, yielding better constraints\footnote{Note that this scaling is for the differential DM flux (eq.~\ref{eq:flux_DM}). For the integrated flux, however, the resulting mass dependence also includes the integrated prompt spectra $\int dN/dE \, dE$, whose value depends on $m_\mathrm{DM}$, the specific code used to infer the DM flux and on the chosen energy range~\cite{2013JHEP...09..077C}.}. This is particularly relevant for the low mass case, as the CTAO reaches the best flux sensitivity at $E = 1 \, \mathrm{TeV}$. Given that the mock data does not include a DM signal, only upper limits are reported for each ring. We compare the projected upper limits with the integrated J-factor computed from the NFW profile (blue lines), where the colored bands represent the uncertainty of the profile estimated by Galactic rotation curves \cite{2021PDU....3200826B, 2017MNRAS.465...76M}. In both cases, the constraints are very strong compared to the NFW profile, and even in the low-mass case B1, the projected upper limits are within the uncertainties estimated for the profile. Compared to the gNFW profile, the J-factors predicted with $\gamma \gtrsim 1-1.1$ (for case B1) and $\gamma \gtrsim 1.3$ (case B2) exceed the projected upper limits.

\bibliographystyle{jsty3-author}
\bibliography{bibliography}

\end{document}